\documentclass[11pt]{article}

\usepackage[utf8]{inputenc}
\usepackage[T1]{fontenc}
\usepackage{mathptmx}

\usepackage[margin=1in, headsep=0.25in]{geometry}

\usepackage{amsmath, amsthm, latexsym, amssymb}
\usepackage{graphicx}
\usepackage{booktabs}
\usepackage{tabularx}
\usepackage{longtable}
\usepackage{threeparttable}
\usepackage{multirow}
\usepackage{multicol}
\usepackage{pdflscape}
\usepackage{float}
\usepackage{array}
\usepackage{enumitem}
\usepackage[round,sort]{natbib}
\usepackage[dvipsnames,table,xcdraw]{xcolor}
\usepackage[colorlinks=true,citecolor=blue,urlcolor=blue,linkcolor=red]{hyperref}
\usepackage{authblk}

\graphicspath{{./Grafici e Tabelle/}}

\newlist{coloritemize}{itemize}{1}
\colorlet{itemizecolor}{black}
\setlist[coloritemize]{label=\textcolor{itemizecolor}{\textbullet}}

\definecolor{RV}{RGB}{252,34,34}
\definecolor{BB}{RGB}{14,75,239}
\definecolor{AT}{RGB}{10,186,181}
\definecolor{RS}{RGB}{252,14,193}
\definecolor{LB}{RGB}{12,133,226}
\definecolor{LLB}{RGB}{175,238,238}
\definecolor{LR}{RGB}{251,207,180}
\definecolor{LLR}{RGB}{243,112,33}

\newcolumntype{P}[1]{>{\raggedright\arraybackslash}p{#1}}
\newcolumntype{C}[1]{>{\centering\arraybackslash}p{#1}}

\title{\textbf{AI: Optimist or Skeptic? The Role of Trust in EU Institutions in Shaping Attitudes Toward AI}}

\author[1]{Fulvio Castellacci}
\author[2]{Enrico D'Ecclesiis}

\affil[1]{TIK Centre for Technology, Innovation and Culture, University of Oslo (UiO), Oslo, Norway}
\affil[2]{Department of Economics ``Marco Biagi'', University of Modena and Reggio Emilia, Modena, Italy}

\date{}

\begin{document}

\maketitle
\thispagestyle{empty}

\begin{abstract}
This paper investigates the determinants of public attitudes toward artificial intelligence (AI) among European citizens, focusing on the role of trust in EU institutions. Drawing on theories of system trust, expert systems, and institution-based trust, we argue that the EU’s regulatory architecture for digital technologies provides a form of structural assurance that shapes AI attitudes. We use a recent Eurobarometer survey conducted in 2024 and published in 2025, providing data on nearly 13,000 respondents across 27 EU countries. Our analysis employs machine learning statistical methods (elastic net, random forest) to estimate and compare the relative importance of different factors. The results show that trust in the EU is the single most important predictor of AI attitudes, outperforming trust in national institutions and a broad set of other individual-level covariates. We also find a pattern of \textit{conditional optimism}: citizens who are more favorable toward AI simultaneously express stronger support for its regulation. These findings suggest that regulatory credibility may function as a precondition for public acceptance of AI, rather than merely a response to its diffusion.
\end{abstract}

\noindent\textbf{Keywords:}
AI; Attitudes; Political trust; EU; Eurobarometer; machine learning models.

\section{Introduction}

Artificial intelligence (AI) is rapidly transforming economies and societies. AI systems are increasingly used in domains ranging from business applications, healthcare and education to hiring, criminal justice, and public administration, promising substantial gains in efficiency, accuracy, and innovation. At the same time, these technologies raise concerns about job displacement, privacy erosion, algorithmic bias, and the concentration of economic power \citep{brauner2025mapping, afroogh2024trust}. \\
A defining feature of AI is the high degree of uncertainty surrounding its trajectory and possible future impacts. Most citizens cannot directly evaluate how AI systems work, what data they rely on, or how they will affect their working and private life. This uncertainty contributes to create a marked polarization between AI optimists, who emphasize the technology’s transformative potential, and AI skeptics, who stress its risks and call for caution. This divide runs through academic research, policy debates and public discourse \citep{karger2026forecasting, mcclain2025how, wilczek2025government}. \\
What determines whether individuals lean toward optimism or skepticism about AI? This question is not only interesting for scholarly research, but it has also considerable practical relevance. Citizens’ attitudes toward AI are not merely passive reflections of technological change; they may shape the pace and direction of that change in the future. Positive attitudes predict greater willingness to adopt and use AI-based tools and services, while negative attitudes predict resistance and skepticism \citep{glikson2020_trustAI, choung2022trust, palm2026trust}. At the aggregate level, the distribution of attitudes across a population is therefore related to the future take-up and diffusion of AI, and this has implications for productivity growth, labor market adjustment, and the international competitiveness of nations. Hence, understanding what drives individuals’ attitudes toward AI is important not only for academic research, but also for the design of effective technology and innovation policy. \\
A recent empirical literature has begun to address this question, producing findings that can be organized around three main theoretical perspectives. The first, rooted in management and organizational psychology, emphasizes individuals’ perceived benefits and risks as the primary drivers of technology acceptance \citep{brauner2025mapping, oshaughnessy2023governs}. The second, grounded in the economics of AI, focuses on exposure to AI through work and the role of occupational context in shaping attitudes \citep{felten2021_aiExposure, bloom2026politics, daly2025shifting}. The third, drawing on sociology and political science, highlights trust in political and regulatory institutions as a key factor, showing that citizens who trust government are more open to use new technologies whose governance they cannot directly monitor \citep{belanger2008_trustEgov, yang2025inaiwetrust, gillespie2023trust}. However, this third strand of literature has focused until now on trust in nationa l institutions, overlooking the role of supranational governance. This is an important gap in the European context, where the European Union has in recent years become the world’s most prominent regulatory actor in the digital domain. \\
This paper addresses this research gap by proposing and testing a new hypothesis: that trust in EU institutions is positively associated with favorable attitudes toward AI among European citizens, net of trust in national institutions and other individual-level characteristics. The theoretical argument that we develop draws on \cite{luhmann1979trust} theory of system trust, \cite{giddens1990consequences} account of trust in expert systems, and \cite{mcknight1998initial} concept of institution-based trust. We argue that the EU’s regulatory architecture for digital technologies – the GDPR, the AI Act, and the broader digital governance framework – provides a form of structural assurance that is particularly relevant for citizens’ evaluations of AI. Since these policies are explicitly designed for the digital domain, they may constitute a more targeted and relevant source of institutional trust than citizens’ generalized confidence in national government. Our analysis of this hypothesis contributes to the literature in several ways: it extends the political trust - technology attitudes relationship from the national to the supranational level; it exploits the domain-specificity of EU digital regulation to test whether domain-specific institutional trust is a meaningful predictor above and beyond generalized national institutional trust; and it has implications for the democratic legitimacy of EU digital regulation. \\
The empirical analysis uses microdata from the Eurobarometer survey 101.4, a recent survey released in spring 2025, that contains a special module on Artificial Intelligence and the Future of Work. The dataset covers nearly 13,000 respondents of working age across 27 EU countries. Using a large number of variables measuring individuals’ AI attitudes, we construct four composite indices that account for distinct dimensions of AI attitudes: general attitudes, effects on work, use at work, and regulation. To analyze the individual-level factors that predict these four indices, we employ a machine learning statistical approach (combining elastic net penalized regression and a random forest model), that is well-suited to assess the relative predictive importance of EU trust \textit{vis-à-vis} a large number of other covariates in the presence of non-linearities and highly correlated predictors. \\
The machine learning statistical models consistently identify trust in the EU as the single most important predictor for three of the four indices, while a variable measuring technology exposure at work turns out as the main predictor only for attitudes toward specific workplace applications. Interestingly, we also document a pattern of what we term \textit{conditional optimism}: the results show that citizens who trust the EU and hold more favorable views of AI also express stronger support for its regulation in the workplace. \\
These findings have direct relevance for the ongoing debate about the relationship between EU regulation and European competitiveness in AI. It is widely debated whether the EU’s regulatory approach to AI, represented in particular by the AI Act, supports or hinders the diffusion and development of AI in Europe. Our results suggest that the relationship between regulation and innovation may be more complementary than the conventional trade-off framing implies. If citizens’ openness to AI depends on their trust in the institutional framework that governs it, then regulatory credibility is not merely a response to technological diffusion but a precondition for public acceptance. The conditional optimism finding reinforces this interpretation: the most pro-AI citizens in our sample are also the most supportive of regulation, suggesting that they view institutional frameworks and policies as what makes AI trustworthy rather than as a constraint on technological progress. \\
The remainder of the paper is organized as follows. Section 2 reviews the recent empirical literature on the determinants of AI attitudes. Section 3 develops the theoretical framework and formulates the hypothesis. Section 4 describes the data and methods. Section 5 presents the results and discussion. Section 6 concludes with policy implications. 

\section{Literature}
Public attitudes toward AI have become a subject of growing scholarly interest. Understanding how individuals perceive, trust, and respond to AI systems is essential for informing policy, guiding responsible use, and anticipating societal impacts \citep{henrique2024_trustAI_mainpath, palm2026trust, pham2025european}. This section reviews the recent empirical literature that investigates the determinants of attitudes toward AI. Extant research can be organized around three main theoretical perspectives. The first, rooted in management and organizational psychology, emphasizes individuals’ perceived benefits and risks as the primary drivers of technology acceptance. The second, grounded in the economics of AI, focuses on exposure to AI through work and the role of occupational context and automation risks in shaping attitudes. The third, drawing on sociology and political science, highlights trust in political and regulatory institutions as a key factor. The following subsections review the recent empirical evidence associated with each of these perspectives.

\subsection{Perceived benefits, risks, and technology acceptance}
The study of technology acceptance has a well-established tradition in management and organizational psychology. \cite{davis1989perceived} introduced the Technology Acceptance Model (TAM), proposing that perceived usefulness and perceived ease of use are the two fundamental determinants of users’ intention to adopt a technology. \cite{venkatesh2003utaut} later combined TAM and other models into the Unified Theory of Acceptance and Use of Technology (UTAUT), identifying four core constructs: performance expectancy, effort expectancy, social influence, and facilitating conditions. A related tradition, rooted in the psychometric paradigm of risk perception, holds that individuals evaluate technologies through a trade-off between anticipated benefits and perceived risks. Together, these frameworks predict that attitudes toward AI will be shaped primarily by individuals’ assessments of what AI can do for them, how easy it is to use, and how its benefits compare to its risks. \\
Several recent studies examine AI attitudes through the lens of technology acceptance models. \cite{glikson2020_trustAI} provided a comprehensive review of empirical research on trust in AI, organizing findings around the distinction between cognitive trust (based on rational assessments of AI capability) and emotional trust (rooted in affective responses), and identifying AI embodiment, anthropomorphism, and task type as key moderators. Extending the TAM model, \cite{choung2022trust} distinguished between human-like trust (perceived benevolence and integrity) and functionality trust (perceived reliability), both of which significantly predict intention to use AI in studies with US students and adults. \\
The risk-benefit trade-off has emerged as a particularly important explanatory mechanism. In Germany, \cite{brauner2025mapping} surveyed a nationally representative sample of about 1,000 adults who evaluated a large number of specific AI micro-scenarios. Perceived risks and benefits together explained a large proportion of variance in value judgments, suggesting that public acceptance is largely driven by a risk-benefit assessment. Technology readiness and AI readiness were associated with more favorable assessments. Similarly, \cite{oshaughnessy2023governs} found that perceived benefit was the dominant driver of support for AI use among more than 3,000 US respondents and 400 technology experts, with cultural values, such as individualism, egalitarianism, and techno-skepticism, also playing a significant role. \\
Individual differences in personality and cognition moderate these perceptions. In Italy, \cite{atzori2025creative} used cluster analysis to identify four attitudinal profiles - Enthusiasts, Alarmed, Critics, and Cautious, with openness to experience as the strongest personality predictor. In Hungary, \cite{orban2025trust} found that respondents with greater self-reported AI understanding and higher openness were less averse to algorithmic decision-making, while most socio-demographic variables did not moderate the treatment effect. Attitude also varies by domain and task complexity: \cite{alasmari2025demographic} showed that in Saudi Arabia trust was higher for simple, repetitive tasks than for high-stakes decisions such as medical diagnosis; and \cite{reinhardt2025who} found that AI literacy was the strongest predictor of trust in AI-generated health information across Austria, Denmark, France, and Serbia. \cite{leschanowsky2024evaluating_chb} reviewed the literature on conversational AI specifically, finding that privacy and security concerns are among the most significant barriers to trust, mediated by perceived control over personal data.

\subsection{Exposure, occupational context, and automation risks} 
A growing body of work in the economics of AI examines how exposure to AI through work shapes both economic outcomes and attitudes. This literature points out that individuals’ attitudes toward AI are likely shaped by the degree to which workers are exposed to AI in their daily working activities, and by their assessment of whether AI complements or threatens their occupational tasks and future job opportunities. \cite{felten2021_aiExposure} developed the AI Occupational Exposure (AIOE) index, which maps specific AI capabilities to occupational tasks, revealing substantial heterogeneity in exposure across occupations and industries. Current research suggests that generative AI disproportionately affects high-skilled, whitecollar occupations \citep{felten2023generative}, while cross-country evidence documents divergent effects by education level, with college-educated workers more likely to transition into AI-complementary roles \citep{cazzaniga2025exposure, calvino2026digital}. \\
Several studies provide evidence consistent with this perspective. \cite{alasmari2025demographic} found that familiarity with AI and frequency of use were the strongest predictors of trust to AI through their work. This pattern is corroborated by qualitative longitudinal evidence: \cite{daly2025shifting} conducted interviews with AI developers, managers and end users, and found that attitudes generally shifted toward more positive orientations as participants gained direct professional experience. The role of occupational sorting is highlighted by \cite{bloom2026politics}, who used Gallup Workforce Panel data (approximately 20,000 US respondents) to show that the widely observed partisan divide in AI adoption is largely compositional: differences in education and occupation between Democrats and Republicans, rather than political ideology itself, explain most of the gap. This finding suggests that workplace exposure is a structural determinant of attitudes that operates through selection into AI-intensive occupations. Further, \cite{karger2026forecasting} surveyed economists, AI professionals, experts and the general public on AI’s economic consequences. Expert disagreement was driven more by beliefs about the consequences of capable AI than by differing views on the pace of development, and policy preferences diverged notably: economists favored targeted retraining programs, while the public showed greater support for universal basic income. The expert-public gap was further documented by \cite{mcclain2025how}: more than 50\% of AI experts anticipated positive societal impact, and 75\% of experts expected AI to benefit them personally.

\subsection{Trust in political and regulatory institutions}
A third perspective draws on the sociological and political science literature on institutional trust. Research on technology adoption in the public sector has long established that citizens’ trust in government institutions is a key determinant of their willingness to adopt new technologies, operating alongside and sometimes independently of individual-level risk perceptions \citep{belanger2008_trustEgov}. More recently, \cite{afroogh2024trust} have argued that trust in AI is a multidimensional construct shaped by human-based, context-based, and technology-based factors, and that institutional trust, i.e. confidence in the organizations responsible for developing, deploying, and regulating AI, is a critical but underexamined dimension. This perspective posits that attitudes toward AI depend not only on individuals’ direct experience or perceptions of usefulness, but also on whether they trust the political and regulatory institutions that govern AI. \\
Several recent studies provide direct evidence for this theoretical framework. \cite{yang2025inaiwetrust}, using a nationally representative US survey of nearly 3,000 respondents, found that trust in scientists was positively associated with AI support both directly and through enhanced benefit perceptions and reduced risk perceptions. Political ideology moderated these relationships: conservatives and liberals responded differently to trust cues from scientific and corporate sources, while media consumption patterns further polarized attitudes along ideological lines. The authors interpret their findings as evidence of a nascent politicization of AI attitudes in the United States, similar to patterns observed with climate change. \\
Cross-national evidence reinforces the importance of institutional trust. \cite{gillespie2023trust}, surveying more than 17,000 respondents across 17 countries, identified perceived governance and regulation as one of four key pathways through which trust in AI is built, alongside tangible experience, cultural attitudes, and individual familiarity. Respondents in emerging economies expressed greater trust than those in Western democracies, suggesting that institutional context shapes expectations about AI governance. \cite{scantamburlo2025aiaeurope} found that across eight European countries, regulation by national authorities was rated as the most important trustbuilding mechanism, while Universities were perceived as the most trusted institutions in the AI domain. The study also revealed a notable divide between more positive Southern and Eastern European nations and more skeptical Northern and Western ones. \cite{wang2025public}, applying multilevel analysis to Pew data from nearly 25,000 respondents in 20 countries, showed that trust in government and scientists was associated with more favorable views, and that country-level cultural factors – particularly higher power distance, individualism, and indulgence – were associated with less favorable perceptions. \\
The most recent Pew survey \citep{poushter2025how}, encompassing more than 28,000 adults in 25 countries, provides a particularly detailed picture of the institutional trust dimension. Trust in various actors to handle AI responsibly differs sharply: 55\% of respondents expressed trust in their own country’s institutions. On average, concern about AI largely outweighed excitement, and higher-income nations were more aware of AI but also more concerned. \cite{oshaughnessy2023governs} further showed that while perceived benefit drove support for AI use, it did not predict attitudes toward AI governance, suggesting that citizens distinguish between the perceived value of AI applications and their confidence in the institutions that are supposed to regulate them.

\section{Theory and hypothesis}

\subsection{Political institutional trust and attitudes toward new technologies}
Why do citizens hold positive or negative attitudes toward technologies they cannot independently evaluate? An important insight comes from \cite{luhmann1979trust} theory of trust as a mechanism for reducing social complexity. For Luhmann, trust allows individuals to act under uncertainty by setting aside risks they cannot directly evaluate. This mechanism applies not only to interpersonal relations but also to institutional systems. Luhmann distinguishes between personal trust, grounded in direct acquaintance and accumulated experience, and system trust, which is confidence in the reliable functioning of large-scale social institutions and technological infrastructures, independently of knowing the specific way in which these operate. Digital technologies, and AI in particular, may be regarded as objects of system trust in Luhmann’s sense: citizens typically cannot evaluate the internal logic of a machine learning model, the data governance practices behind a public digital service, or the safety mechanisms embedded in an automated decision-making system. They must instead trust the institutional framework that surrounds and governs these systems. As Luhmann anticipated, the demand for system trust increases in proportion to the complexity and opacity of the systems that structure social life \citep{luhmann1979trust}. \\
\cite{giddens1990consequences, giddens1991modernity} offers a complementary account from the sociology of modernity. Central to Giddens’s framework is the concept of disembedding: modern social relations are increasingly “lifted out” of local contexts and restructured across time and space by expert systems, such as large-scale institutional arrangements, including technological infrastructures, whose internal workings are opaque to most participants. Trust in abstract systems, for Giddens, is not grounded in understanding but precisely in the absence of full understanding \citep{giddens1990consequences}. Since citizens cannot evaluate digital technologies directly, their attitudes depend heavily on their confidence in the institutional framework, such as the regulatory bodies, government agencies, and expert communities, that manages and oversees these systems on their behalf. Giddens further emphasizes that system trust is mediated through “access points”: the visible encounters between citizens and institutional representatives through which abstract trust is reinforced or eroded. This suggests that the quality of political communication about AI governance may be as important as the governance itself in shaping public attitudes. In short, the contributions of Luhmann and Giddens have in common a central insight: in technologically complex societies, political institutional trust is a necessary foundation for citizens’ engagement with technologies they cannot independently evaluate \citep{bodo2021mediated, shapiro1987social}. \\
Within political science, two major theoretical traditions explain the formation of political trust, with different implications for its relationship to technology attitudes. The institutionalist (or performance-based) approach treats political trust as endogenous, i.e. shaped by citizens’ evaluations of how well institutions perform. Trust is granted or withheld based on perceptions of institutional competence, fairness, and responsiveness \citep{hetherington1998political, mishler2001origins}. Translated to the technology domain, this approach predicts that citizens who perceive government as effective and accountable will be more likely to trust AI governance, and therefore form more positive attitudes toward AI. The culturalist approach, by contrast, treats political trust as exogenous, i.e. rooted in deeply held cultural values, socialization experiences, and generalized social trust dispositions that predate specific personal experiences with the institutional environment \citep{almond1963civic, putnam1993making, inglehart1997modernization}. According to this view, societies with high levels of generalized interpersonal trust and civic culture will tend to show more positive orientations toward technology governance, not because of a better institutional performance but because of a broader predisposition to cooperate with collective institutions. Empirical evidence supports both approaches as complementary: performance-based trust and culturally grounded dispositions jointly shape attitudes toward advanced technologies across national contexts \citep{mishler2001origins}. \\
A third theoretical tradition, rooted in information systems research, provides a more microlevel account. \cite{mcknight1998initial} developed the concept of institution-based trust to explain how trust in new technologies can form in the absence of prior experience. The framework distinguishes two components: structural assurance (the belief that institutional safeguards such as laws, regulations, and certification standards protect citizens from harmful outcomes) and situational normality (the belief that the technology deployment context is proper and well functioning). Both components predict willingness to adopt a new technology and openness to its potential benefits. This framework has been widely applied in the e-government literature to explain why trust in government is a strong predictor of citizens’ willingness to use digital public services, often outperforming perceived ease of use and perceived usefulness \citep{carter2005utilization, warkentin2002encouraging}. The core prediction is that when citizens believe their government has enacted effective and credible regulation of digital technologies, this institutional assurance reduces perceived risk and increases positive attitudes toward the technologies in question. \\
These theoretical frameworks generate several mechanisms through which political trust shapes technology attitudes. The first and most extensively documented is regulatory legitimacy and risk mediation: confidence in government’s capacity to regulate digital technologies reduces citizens’ perceived risks, which in turn generates more positive attitudes. This pathway implies that institutional trust operates not directly on attitudes but through the intermediate variable of risk perception \citep{gillespie2023trust}. A second mechanism is compensatory trust, whereby institutional confidence substitutes for individual technical literacy. Citizens who cannot evaluate AI on technical grounds may delegate that evaluation to institutions they trust – a pattern demonstrated most clearly in the context of internet voting, where institutional trust is a stronger predictor of adoption than technological trust or technical understanding \citep{romanov2025state, abdala2025trust}. A third mechanism operates through governance accountability signalling: visible oversight mechanisms, independent auditing, and transparent communication strengthen citizens’ confidence that the institutional system is trustworthy, which extends to the technologies that the system governs. Conversely, the deployment of AI systems perceived as opaque and beyond democratic control erodes institutional trust and generates more negative attitudes \citep{robles2025artificial}. Procedural justice theory reinforces this mechanism: citizens evaluate institutional legitimacy not only by outcomes but by the fairness of the process through which decisions are made \citep{tyler1990why}. Research on government surveillance in Germany has confirmed that political trust significantly increases acceptance of technologies whose governance cannot directly be monitored by the citizens, with a stronger effect among well informed citizens \citep{trudinger2017trusting}.

\subsection{From national to supranational institutional trust: the role of the European Union}
The literature reviewed above has established that trust in political institutions is a key determinant of attitudes toward digital technologies and AI. However, existing research has focused almost exclusively on trust in national institutions, i.e. national governments, parliaments, and domestic regulatory agencies. This focus, while understandable in studies of e-government and national technology adoption, overlooks a critical dimension of the contemporary governance landscape: the role of supranational institutions. In the European context, this omission is particularly relevant, because the European Union has become the world’s most visible regulatory actor in the digital domain. \\
Over the past decade, the EU has established a comprehensive regulatory architecture for digital technologies that has no equivalent at the national level in most member states. The General Data Protection Regulation (GDPR, 2018), the Digital Services Act (2022), the Digital Markets Act (2022), and the AI Act (2024) have positioned the EU as the primary institutional actor governing how digital technologies and AI are developed, deployed, and used within Europe. Public discourse about digital technology governance in European countries is therefore increasingly framed at the EU level. This does not mean that citizens have ceased to associate technology governance with national authorities; national data protection agencies, domestic media, and local service providers remain important points of contact. However, the growing visibility of EU-level regulation means that, for a significant segment of the European public, cognitive associations between AI regulation and institutional responsibility may be at least partly anchored at the supranational level. \\
This observation has important theoretical implications when considered through the lens of the frameworks discussed above. From a Luhmann's perspective, the EU constitutes a distinct object of system trust. Because the EU is more abstract, more remote, and less embedded in citizens’ daily experiences than national government, trust in it functions more purely as system trust, i.e. confidence in an overarching institutional architecture rather than a performance evaluation of a proximate authority. Citizens cannot easily evaluate EU performance on the basis of personal service experiences the way they evaluate their national government; they must rely on more symbolic, legitimacy-based assessments. This kind of depersonalized, abstract institutional trust may be particularly relevant for trust in AI and digital systems, which are themselves abstract, remote, and evaluated symbolically rather than through direct technical understanding. \\
From the perspective of \cite{mcknight1998initial} institution-based trust framework, the EU offers a distinctive form of structural assurance. The GDPR, the AI Act, and the broader EU digital regulatory framework provide a visible and widely communicated set of institutional safeguards. Because these instruments are specifically designed for the digital domain, they may constitute a more domain-specific form of structural assurance than generalized trust in national government, which encompasses a far broader and more heterogeneous range of policy associations. Citizens who evaluate the credibility of AI governance may therefore be responding more to the EU regulatory framework, which is directly and specifically associated with digital technology oversight, than to their general confidence in national political institutions. \\
An important alternative interpretation must be acknowledged, though. Trust in EU institutions may possibly be correlated with other individual-level characteristics, among which personal and political values, such as cosmopolitan, pro-integration, and pro-science value orientations, a set of values that independently predict openness to technological change and global regulatory cooperation \citep{hooghe2005calculation, norris2019cultural}. It is therefore possible that an observed association between EU trust and positive AI attitudes reflects not only the institutional-assurance mechanism proposed here, but rather a common underlying orientation toward modernization and international cooperation that drives both EU trust and technology openness. This confounding risk is inherent in cross-sectional observational research and cannot be fully eliminated. Our empirical analysis will therefore control for a broad set of individual-specific characteristics, including also value-related covariates, in order to isolate the institutional-trust channel to the extent possible. The primary theoretical claim of this paper, however, centres on domain-specific structural assurance: the argument is that the EU’s concrete and visible regulatory role in the digital domain gives EU trust a direct institutional mechanism that is conceptually distinct from, and not reducible to, generalized pro-European sentiment. \\
Despite the theoretical arguments that we develop here, the existing empirical literature has paid surprisingly little attention to the distinction between national and supranational institutional trust as predictors of technology attitudes. Most cross-national studies using European survey data, including those based on Eurobarometer surveys, treat institutional trust as a single construct anchored in national government, or include EU trust items without using the national-supranational distinction as a primary analytical focus. This represents an important gap in the literature. On the basis of this discussion, we formulate the following hypothesis. \\
\textbf{Hypothesis.} Trust in the European Union is positively associated with favorable attitudes toward artificial intelligence among European citizens, net of trust in national institutions and other individual-level characteristics.

\section{Data and methods}

\subsection{Data and indicators}

\textbf{Data source.} The empirical analysis makes use of microdata from the Eurobarometer survey 101.4. This is a recent survey that was released in spring 2025, that contains a special module on Artificial Intelligence and the Future of Work. The data comprises 12,843 respondents of working age (18–65) across 27 European countries. \footnote{Austria (AT), Belgium (BE), Bulgaria (BG), Cyprus (CY), Czech Republic (CZ), Germany (DE), Denmark (DK), Estonia (EE), Spain (ES), Finland (FI), France (FR), Greece (GR), Croatia (HR), Hungary (HU), Ireland (IE), Italy (IT), Lithuania (LT), Luxembourg (LU), Latvia (LV), Malta (MT), Netherlands (NL), Poland (PL), Portugal (PT), Romania (RO), Sweden (SE), Slovenia (SI), Slovakia (SK).}

\textbf{Outcome variables: AI attitudes.} The survey’s special module on Artificial Intelligence and the Future of Work includes several questions that ask individuals about their attitudes regarding AI and recent digital technologies, providing rich and detailed information about AI trust and perceptions of citizens in European countries. Specifically, we use 23 questions that ask individuals about their opinions about the impacts that AI will have on the economy and society, the effects it will have on working life, its usefulness for carrying out different working tasks, and the need to regulate its use in the workplace. All items are defined on a 1-4 ordinal scale, where 1 corresponds to a more negative and pessimistic attitude towards AI and its effects, and 4 corresponds to a more positive and optimistic opinion. \footnote{Regarding the questions about the need for regulation, these are defined such as a value of 1 corresponds to strong support for regulation of AI at work, reflecting a more negative attitude toward AI; whereas a value of 4 corresponds to no support for regulation of AI, reflecting a more positive attitude toward digital technologies.} Table A1 in the appendix provides a definition of all these items. Table \ref{tab:desc_original_items} reports descriptive statistics for the whole sample.

\begin{longtable}{p{8.4cm}ccccc}
\caption{Descriptive statistics for original item-level variables}
\label{tab:desc_original_items}\\
\hline
Variable & N & Mean & SD & Min & Max \\
\hline
\endfirsthead

\hline
Variable & N & Mean & SD & Min & Max \\
\hline
\endhead

\hline
\multicolumn{6}{r}{\textit{Continued on next page}} \\
\endfoot

\hline
\endlastfoot

\multicolumn{6}{l}{\textbf{General attitudes}} \\
~~~Impact on economy & 11,114 & 2.939 & 0.719 & 1 & 4 \\
~~~Impact on society & 11,114 & 2.796 & 0.776 & 1 & 4 \\
~~~Impact on quality of life & 11,114 & 2.921 & 0.717 & 1 & 4 \\
~~~Impact on social security benefits & 11,114 & 2.973 & 0.735 & 1 & 4 \\
~~~Helps people with their tasks & 11,114 & 2.888 & 0.809 & 1 & 4 \\
\hline

\multicolumn{6}{l}{\textbf{Effects on work}} \\
~~~General perception in workplace & 12,843 & 2.819 & 0.787 & 1 & 4 \\
~~~Do boring or repetitive jobs & 12,843 & 2.942 & 0.853 & 1 & 4 \\
~~~Increase task completion pace & 12,843 & 3.035 & 0.783 & 1 & 4 \\
~~~Used to make accurate decisions in workplace & 12,843 & 2.671 & 0.883 & 1 & 4 \\
~~~Should be used more widely outside workplace & 12,843 & 2.609 & 0.863 & 1 & 4 \\
\hline

\multicolumn{6}{l}{\textbf{Use at work}} \\
~~~Gathering additional information on applicants & 12,843 & 2.449 & 0.904 & 1 & 4 \\
~~~Selecting applicants for jobs & 12,843 & 2.278 & 0.899 & 1 & 4 \\
~~~Allocating tasks to workers & 12,843 & 2.578 & 0.873 & 1 & 4 \\
~~~Collecting, processing, or storing workers' data & 12,843 & 2.492 & 0.913 & 1 & 4 \\
~~~Improving workers' safety or security & 12,843 & 2.893 & 0.859 & 1 & 4 \\
~~~Monitoring workers & 12,843 & 2.240 & 0.899 & 1 & 4 \\
~~~Assessing workers' performance & 12,843 & 2.365 & 0.888 & 1 & 4 \\
~~~Automatically firing workers & 12,843 & 1.721 & 0.887 & 1 & 4 \\
\hline

\multicolumn{6}{l}{\textbf{Regulation for work}} \\
~~~Workers' privacy & 12,843 & 1.609 & 0.805 & 1 & 4 \\
~~~Fully automated decision-making processes & 12,843 & 1.830 & 0.868 & 1 & 4 \\
~~~Automated monitoring of employees & 12,843 & 1.934 & 0.869 & 1 & 4 \\
~~~Transparency in HR decision-making & 12,843 & 1.819 & 0.834 & 1 & 4 \\
~~~Representatives in the design of new technologies & 12,843 & 1.841 & 0.808 & 1 & 4 \\
\end{longtable}

\begin{figure}[H]
    \centering
    \includegraphics[width=0.6\textwidth]{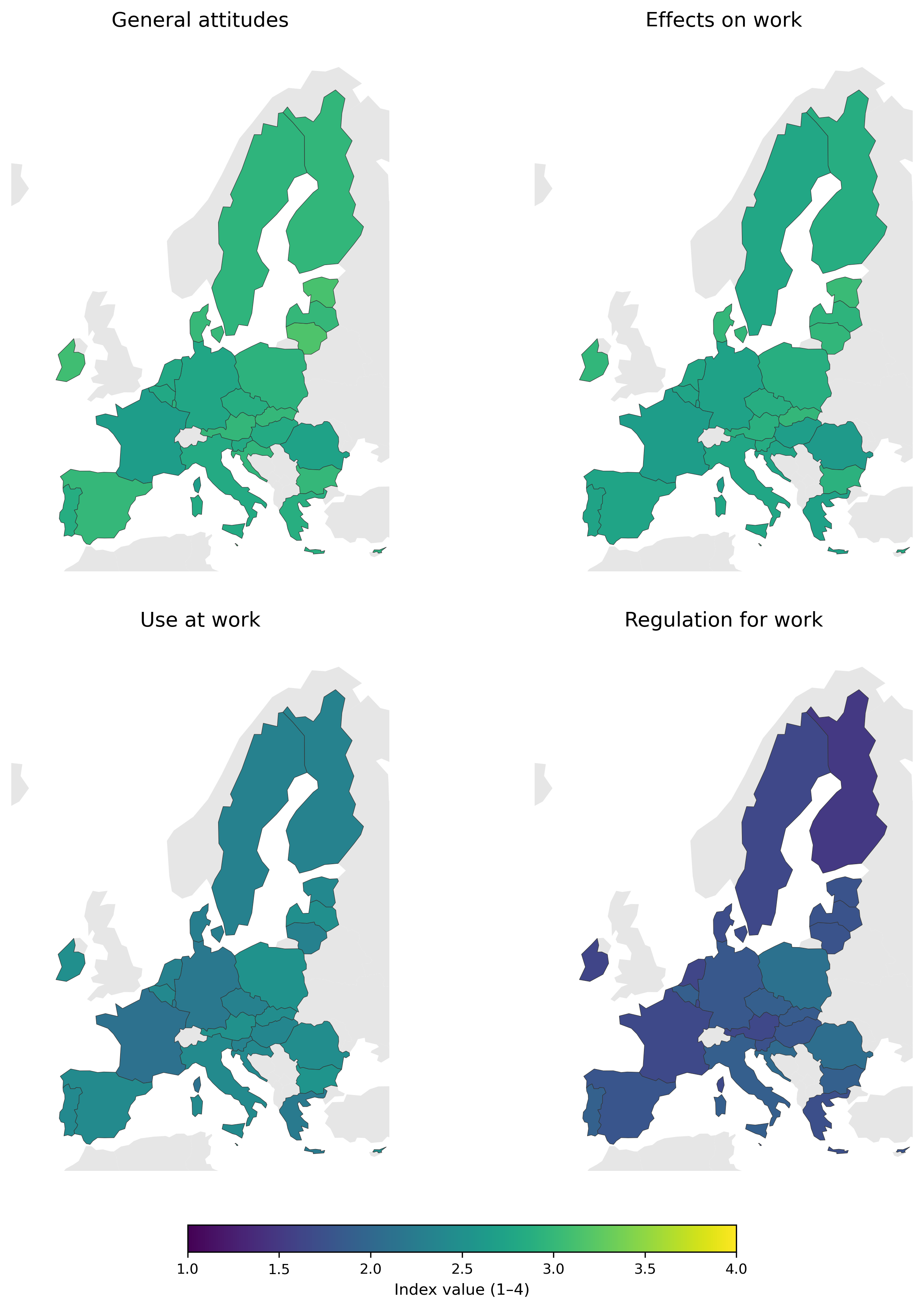}
    \caption{Country-level distribution of AI attitude indices (absolute scale 1--4).}
    \label{fig:country_maps_abs}
\end{figure}

A common issue in this type of survey data is that many variables that reflect similar underlying conceptual constructs tend to be highly correlated with each other. To address this issue, we first carried out a correlation analysis of all variables in the survey that measure AI attitudes (through correlation heatmaps); then, we run a principal component analysis, in order to extract, out of the 23 single items, some main factors that explain most of the variability in the data. The results of principal component analysis (reported in the online appendix) show clearly that our outcome variables can be well summarized by means of four factors, which corresponds well with the definition of the questions in the survey: (1) general attitudes about the future impacts of AI on the economy and society; (2) its effects on working life; (3) its usefulness for carrying out different working tasks; (4) the need to regulate its use in the workplace. These four factors represent distinct and complementary aspects of individuals’ AI attitudes, and they are the four outcome variables that we subsequently use in the empirical analysis. Table \ref{tab:desc_indices} reports descriptive statistics for these outcome variables. Figure \ref{fig:country_maps_abs} presents a map showing the average value of European countries for each of these variables, and table S3 in the online appendix reports country-level means. These descriptives by country illustrate that the extent of cross-country differences in (mean) AI attitudes are on the whole quite limited. As noted below, our analysis will therefore not focus on cross-country differences, but it will instead analyze determinants of AI attitudes \textit{within} each country.

\begin{table}[!htbp]
\centering
\caption{Descriptive statistics for composite indices}
\label{tab:desc_indices}
\small
\renewcommand{\arraystretch}{1.1}
\begin{tabular}{lccccc}
\hline
Index & N & Mean & SD & Min & Max \\
\hline
General attitudes   & 11,114 & 2.903 & 0.578 & 1 & 4 \\
Effects on work     & 12,843 & 2.815 & 0.606 & 1 & 4 \\
Use at work         & 12,843 & 2.377 & 0.654 & 1 & 4 \\
Regulation for work & 12,843 & 1.807 & 0.651 & 1 & 4 \\
\hline
\end{tabular}
\end{table}

\textbf{Predictors and control variables.} The Eurobarometer survey has a large number of questions that we use to construct our set of predictors and control variables. We organize these covariates into different blocks based on previous literature, and in the attempt to consider a large number of factors that have previously been pointed out as important determinants of individuals’ attitudes toward AI. The first group of variables measure institutional trust: trust in EU (the key factor investigated in this paper), trust in national institutions, and political interest. These are ordinal variables measured on a 1-5 scale. These variables reflect the literature noted in sec. 2.3. \\
The second set of variables represent different measures of AI exposure at work and occupational characteristics of respondents: AI exposure, occupation type, sector of occupation, size of the firm/organization, and employment status. They are either dummies or categorical variables. These variables control for factors that are studied the literature noted in sec. 2.2. The third group of variables control for a large number of individual characteristics of the respondents: education level, Internet use intensity, financial conditions, life satisfaction (subjective well-being), age, gender, foreign background, household size, and children in household. Some of these variables measure factors that are discussed in the literature reviewed in sec. 2.1 (on perceived benefits and costs of AI use, and the related moderating variables); others are standard individual-level controls. Finally, a fourth group of variables represent contextual characteristics of the place where each individual works: type of community (urban \textit{vs} rural), region (NUTS1 level), and country of residence. Table S2 in the online appendix provides a definition of these predictors and control variables. Table \ref{tab:indep_vars_desc} reports descriptive statistics for the whole sample (average of all European countries).

\begin{longtable}{lccccc}
\caption{Descriptive statistics of independent variables}
\label{tab:indep_vars_desc}\\

\toprule
Variable & Obs & Mean & SD & Min & Max \\
\midrule
\endfirsthead

\toprule
Variable & Obs & Mean & SD & Min & Max \\
\midrule
\endhead

\bottomrule
\endfoot

\bottomrule
\endlastfoot

\multicolumn{6}{l}{\textbf{Political engagement and institutional trust}}\\
\midrule
Trust in EU                     & 12\,820 & 3.47 & 0.90 &  1 &  5 \\
Trust in national institutions  & 12\,761 & 2.51 & 0.94 &  1 &  4 \\
Political interest              & 12\,843 & 2.79 & 0.89 &  1 &  4 \\
\midrule
\multicolumn{6}{l}{\textbf{AI exposure and occupation characteristics}}\\
\midrule
Exposure to AI at work          & 12\,798 &     &     &  1 &  3 \\
~~~High exposure          & 3\,762 &  0.294   &     &   &   \\
~~~Low exposure          & 8\,119 &   0.634  &     &   &   \\
~~~Never worked          & 917 &  0.072   &     &   &   \\
Occupation                      & 12\,843 &     &     &  1 &  7 \\
~~~Self-employed                       & 1\,408 &   0.11  &     &   &   \\
~~~Managers                       & 2\,419 &  0.188   &     &   &   \\
~~~Other white collars                       & 2\,857 &   0.223  &     &   &   \\
~~~Manual workers                       & 3\,696 &  0.288   &     &   &   \\
~~~House persons                       & 592 &  0.046   &     &   &   \\
~~~Unemployed                       & 697 &   0.054  &     &   &   \\
~~~Students                       & 1\,174 &   0.091  &     &   &   \\
Sector of activity              & 12\,832 &     &     &  1 &  9 \\
~~~Agriculture, forestry and fishing              & 408 & 0.032    &     &   &   \\
~~~Manufacturing              & 1\,801 &  0.14   &     &   &   \\
~~~Logistics              & 742 &   0.058  &     &   &   \\
~~~Service, inc. retail trade, accom..               & 4\,749 & 0.37    &     &   &   \\
~~~Public sector               & 2\,414 &  0.188   &     &   &   \\
~~~House persons              & 592 &  0.046   &     &   &   \\
~~~Unemployed              & 697 &  0.054   &     &   &   \\
~~~Students              & 1\,174 &   0.092  &     &   &   \\
~~~Other              & 255 & 0.02    &     &   &   \\
Workplace size                  & 12\,809 &     &     &  1 &  6 \\
~~~1                  & 694 &  0.054   &     &   &   \\
~~~2–9                  & 2\,857 &  0.223   &     &   &   \\
~~~10-49                  & 3\,651 &  0.285   &     &   &   \\
~~~50-250                  & 1\,943 &  0.152   &     &   &   \\
~~~More than 250                  & 1\,201 &  0.094   &     &   &   \\
~~~No workers                  & 2\,463 & 0.192    &     &   &   \\
Employment status               & 12\,843 &     &     & 1  &  3 \\
~~~Self-employed               & 1\,408 &  0.11   &     &   &   \\
~~~Employed               & 8\,972 &  0.699   &     &   &   \\
~~~Not working               & 2\,463 &  0.192   &     &   &   \\
\midrule
\multicolumn{6}{l}{\textbf{Individual characteristics}}\\
\midrule
Education                       & 12\,838 & 2.42 & 0.90 &  1 &  4 \\
Internet use                    & 12\,843 & 2.94 & 0.27 &  1 &  3  \\
Financial conditions          & 12\,788 & 2.57 & 0.61 &  1 &  3 \\
Life satisfaction               & 12\,829 & 3.13 & 0.64 &  1 &  4 \\
Age                             & 12\,843 & 41.82 & 12.84 & 18 & 65 \\
Gender                          & 12\,843 &  &  &  1 &  3 \\
~~~Man                          & 6\,094 & 0.475 &  &   &   \\
~~~Woman                          & 6\,716 & 0.523 &  &   &   \\
~~~Other / prefer not to say                          & 33 & 0.003 &  &   &   \\
Foreigner background            & 12\,843 & 0.08 & 0.27 &  0 &  1 \\
Household size                  & 12\,843 & 2.69 & 1.07 &  1 &  4 \\
Children $<15$ in household     & 12\,843 & 0.33 & 0.47 &  0 &  1 \\
\midrule
\multicolumn{6}{l}{\textbf{Contextual factors}}\\
\midrule
Community type                  & 12\,841 & 2.03 & 0.81 &  1 &  3\\
Country                         & 12\,843 &    &     &  1 & 27 \\
\end{longtable}

\noindent\parbox{\textwidth}{%
\small
\textit{Note:} For continuous and ordinal variables, the table reports the number of non-missing observations, mean, standard deviation, minimum, and maximum. For variables used as categorical predictors, the main row reports the number of non-missing observations and the range of the categorical coding, while indented rows report each category separately: the \textit{Obs} column gives the number of respondents in that category, and the \textit{Mean} column gives the corresponding share over the non-missing observations of that variable. Applying listwise deletion on the set of selected independent variables reduces the estimation sample by approximately 2.02\% (260 observations).
}

\subsection{Methods of analysis}
The purpose of the empirical analysis is to investigate the determinants of AI attitudes of individuals, and in particular to point out the relative importance of the new variable tested in this paper, trust in EU institutions, \textit{vis-à-vis} other factors previously pointed out in the literature. To achieve this objective, we employ a machine learning (ML) statistical approach. Compared to standard parametric models, such as OLS, ML models are better suited to assess the relative predictive importance of a large set of potentially correlated covariates, and to handle potential complex non-linearities and interactions among the predictive features. As ML shifts the focus from inference to prediction, our analysis does not seek to achieve causal inference regarding the relationships between features (covariates) and outcome variables; instead, our focus is to point out those features that are more important than others to predict the outcomes. Specifically, our analysis proceeds in three steps. \\
\textbf{1. Elastic net penalized regression:} The elastic net regression \citep{zou2005regularization} augments the OLS loss function with a convex combination of an $L_1$ (lasso) and an $L_2$ (ridge) penalty on the coefficient vector, with a mixing parameter $\alpha \in [0,1]$ governing the balance between the two and an overall penalty strength $\lambda$. Both tuning parameters are selected by $k$-fold cross-validation to minimize out-of-sample prediction error. Relative to OLS, this approach presents three advantages that are particularly relevant in our setting, where the candidate predictors are numerous and partly collinear. First, the $L_1$ component performs automatic variable selection by shrinking some coefficients exactly to zero, yielding a sparse and more interpretable model. Second, the $L_2$ component stabilizes coefficient estimates in the presence of multicollinearity and remains well-defined when the number of predictors is large relative to the sample size. Third, by trading a small amount of bias for a substantial reduction in variance, the penalty improves predictive performance and reduces the risk of overfitting. In our estimations, country fixed effects are partialled out prior to penalized estimation. Specifically, both the outcome and the covariate matrix are residualized with respect to country dummies before fitting the Elastic Net model. This approach ensures that variable selection is driven exclusively by within-country variation, and it preserves comparability with a baseline OLS approach. \\
\textbf{2. Random forest:} As a complementary approach, we estimate a random forest \citep{breiman2001random}. A random forest is an ensemble of regression trees, each grown on a bootstrap sample of the data; at every split, the algorithm considers only a random subset of the candidate predictors, and the final prediction is obtained by averaging across trees. The intuition is that individual trees are high-variance, low-bias learners whose idiosyncratic errors are substantially reduced by averaging, while the randomization of predictors at each split prevents a few strong predictors from dominating the ensemble. Relative to OLS, the random forest offers two advantages that are well suited to modeling attitudes toward AI. First, it imposes no functional-form assumptions and naturally accommodates nonlinearities and higher-order interactions among predictors without requiring to specify them ex ante. Second, it is robust to multicollinearity, to irrelevant predictors, and to differences in variable scale, and it handles mixed continuous and categorical inputs. We tune the number of trees, the number of predictors sampled at each split, and the minimum node size by k-fold cross-validation, and we assess the relative importance of each predictor using permutation-based variable importance measures, which quantify the decrease in out-of-sample predictive accuracy when the values of a given predictor are randomly permuted. The purpose of the random forest model is not to replace the Elastic Net, but rather to assess whether the main predictors identified in linear, penalized models remain relevant when linearity and additivity assumptions are relaxed. Hence, we use the Random Forest as a way to assess robustness for variable relevance. The Random Forest is estimated on the same outcome-specific stable samples used for the Elastic Net, after partialling out country fixed effects from both outcomes and covariates. This ensures that comparisons across methods are based on identical within-country variation. Model tuning is performed via cross-validation, and predictive performance is evaluated out of sample using mean squared error. \\
\textbf{3. Benchmarking predictive performance with advanced learners.} After estimating these ML models, the next step in the analysis is to compare their predictive performance with advanced learners. Specifically, we estimate more flexible machine-learning algorithms commonly used in modern predictive applications: the Gradient Boosting model, that captures complex non-linearities and interactions through sequential tree-based fitting; and the Super Learner ensemble, that combines multiple base learners through cross-validated stacking. Both approaches are estimated on the same sample and evaluated using identical cross-validation folds and performance metrics, ensuring full comparability with the Elastic Net and Random Forest models. These methods are not employed for variable selection or substantive interpretation. Instead, they are used exclusively to assess the upper bound of predictive accuracy achievable with the available data. Comparing their performance with that of the Elastic Net and Random Forest allows us to evaluate whether gains in predictive accuracy arise from relaxing linearity and additivity constraints, or whether predictability is inherently limited by the informational content of the covariates. This benchmarking exercise provides an assessment of the trade-off between interpretability and predictive accuracy. If more flexible learners yield only marginal improvements over simpler models, this suggests that the key drivers of attitudes towards AI are well captured by more parsimonious specifications. Conversely, substantial performance gains would indicate the presence of complex structures not fully accounted for by linear or additive models.

\section{Results}

\textbf{OLS results.} First, we present results of a simple OLS linear model that regresses each outcome variable (i.e. each of the four indices of AI attitudes) on the set of covariates and control variables noted in sec. 4.1. Due to its broad popularity in applied research in the social sciences, the OLS will be used here simply as a benchmark to facilitate interpretation of the subsequent ML results. Table \ref{tab:fe_ols_beta_p_4indices} reports standardized OLS coefficients from regressions of each of the four AI attitude indices on the full set of covariates, with country fixed effects included. The key finding is that trust in the EU emerges as the strongest single predictor across three of the four outcome variables. The standardized coefficient is 0.236 for General attitudes, 0.217 for Effects on work, and 0.162 for Use at work, all significant at the 0.1\% level. For the Regulation index, trust in the EU has a coefficient of $-0.082$ ($p < 0.001$), indicating that individuals who trust the EU more tend to express stronger support for regulation of AI at work. Trust in national institutions is also positively and significantly associated with General attitudes ($\beta = 0.108$), Effects on work ($\beta = 0.123$), and Use at work ($\beta = 0.120$), but it is not significant for the Regulation index ($\beta = 0.008$, $p = 0.241$). The coefficients for EU trust are consistently larger than those for national trust in the first three indices, supporting the theoretical expectation that supranational trust carries additional predictive content beyond generalized national institutional trust. \\
Among the remaining covariates, several patterns are noteworthy. Technology exposure at work is strongly associated with the Use at work index: respondents with low exposure score substantially lower ($\beta = -0.409$), and those who never worked show a similar negative gap ($\beta = -0.177$), relative to the high-exposure reference category. This is consistent with the economics of AI literature, which emphasizes direct occupational experience as a key driver of workplace-related attitudes \citep{daly2025shifting, calvino2026digital}. Further, life satisfaction is positively and significantly associated with all four indices (with a negative sign for Regulation, indicating stronger support for regulation). Age is negatively associated with all four outcomes, suggesting that younger respondents hold more favorable attitudes toward AI and are simultaneously more supportive of regulation. Women tend to hold slightly less positive views than men on General attitudes, Effects on work, and Use at work, consistent with the gender gap documented in the TAM-related literature \citep{brauner2025mapping, alasmari2025demographic}. Internet use is positively associated with more optimistic attitudes across the first three indices, in line with the previous finding that digital familiarity reduces perceived risk \citep{araujo2020trust}. \\
A noteworthy pattern emerges when comparing the results across the four indices. The covariates that are associated with more optimistic AI attitudes on the first three indices -- i.e. trust in the EU, trust in national institutions, political interest, education, internet use, and life satisfaction -- tend to be simultaneously associated with stronger support for regulation of AI at work. In other words, individuals who are more favorable toward AI also tend to call for more regulation of its use in the workplace. This suggests a pattern of what might be called \textit{conditional optimism}: respondents are positive about AI not in spite of regulation but in conjunction with it. Rather than seeing regulation and technological openness as opposing positions, the more engaged and trusting respondents appear to regard institutional oversight as part of what makes AI acceptable.

\begingroup
\footnotesize
\setlength{\tabcolsep}{3pt}
\renewcommand{\arraystretch}{1.05}

\begin{longtable}{@{}p{5.6cm}p{2.05cm}p{2.05cm}p{2.05cm}p{2.05cm}@{}}
\caption{OLS with country fixed effects: standardized coefficients ($\beta$) and p-values}
\label{tab:fe_ols_beta_p_4indices}\\
\hline
 & \textbf{General} & \textbf{Effects} & \textbf{Use} & \textbf{Regulation} \\
\hline
\endfirsthead

\hline
 & \textbf{General} & \textbf{Effects} & \textbf{Use} & \textbf{Regulation} \\
\hline
\endhead

\hline
\multicolumn{5}{r}{\small\itshape Continued on next page}\\
\endfoot

\hline
\multicolumn{5}{@{}p{13.8cm}@{}}{\footnotesize\textit{Notes:} Entries are standardized coefficients ($\beta$). The value in parentheses below each coefficient is the p-value. Significance: *** $p<0.01$, ** $p<0.05$, * $p<0.10$. Country fixed effects are included but not reported.}\\
\endlastfoot

Trust in EU & 0.236*** & 0.217*** & 0.162*** & -0.082*** \\
 & (<0.001) & (<0.001) & (<0.001) & (<0.001) \\

Trust in national institutions & 0.108*** & 0.123*** & 0.120*** & 0.008 \\
 & (<0.001) & (<0.001) & (<0.001) & (0.241) \\

Political interest & 0.041*** & 0.049*** & 0.023*** & -0.058*** \\
 & (<0.001) & (<0.001) & (<0.001) & (<0.001) \\

\textit{Exposure to AI at work} &  &  &  &  \\
\quad Low & -0.152*** & -0.202*** & -0.409*** & 0.023** \\
 & (<0.001) & (<0.001) & (<0.001) & (0.037) \\
\quad Never worked & -0.040*** & -0.067*** & -0.177*** & 0.016 \\
 & (0.005) & (<0.001) & (<0.001) & (0.599) \\

\textit{Occupation} &  &  &  &  \\
\quad Managers & -0.001 & -0.010 & 0.011 & -0.024 \\
 & (0.947) & (0.614) & (0.604) & (0.335) \\
\quad Other white collars & 0.012 & -0.013 & 0.006 & -0.006 \\
 & (0.564) & (0.517) & (0.760) & (0.785) \\
\quad Manual workers & -0.027 & -0.056*** & -0.041** & -0.003 \\
 & (0.184) & (0.004) & (0.042) & (0.906) \\

\textit{Sector of activity} &  &  &  &  \\
\quad Agriculture, forestry and fishing & -0.020* & -0.026** & -0.021** & -0.026*** \\
 & (0.056) & (0.041) & (0.041) & (0.008) \\
\quad Logistics & 0.008 & -0.005 & -0.005 & 0.006 \\
 & (0.739) & (0.842) & (0.842) & (0.814) \\
\quad Services (incl.\ retail, accommodation, transport, food) & 0.008 & -0.012 & -0.012 & 0.023 \\
 & (0.585) & (0.439) & (0.439) & (0.187) \\
\quad Public sector & -0.004 & -0.030*** & -0.030*** & 0.006 \\
 & (0.734) & (0.001) & (0.001) & (0.777) \\
\quad Other & 0.002 & -0.005 & -0.005 & 0.001 \\
 & (0.973) & (0.954) & (0.954) & (0.988) \\

\textit{Workplace size} &  &  &  &  \\
\quad 1 employee & -0.014 & -0.010 & -0.025*** & -0.004 \\
 & (0.151) & (0.719) & (0.001) & (0.894) \\
\quad 10--49 employees & -0.012 & -0.012 & -0.022** & -0.001 \\
 & (0.300) & (0.488) & (0.023) & (0.954) \\
\quad 50--250 employees & 0.013 & -0.043*** & -0.001 & 0.021 \\
 & (0.240) & (0.002) & (0.946) & (0.294) \\
\quad More than 250 employees & 0.002 & -0.040*** & 0.022** & 0.038*** \\
 & (0.854) & (0.007) & (0.024) & (0.006) \\

\textit{Employment status} &  &  &  &  \\
\quad House persons & -0.018 & -0.050*** & -0.039 & -0.010 \\
 & (0.604) & (0.002) & (0.254) & (0.790) \\
\quad Unemployed & -0.014 & -0.023* & -0.041 & -0.001 \\
 & (0.687) & (0.093) & (0.206) & (0.987) \\
\quad Retired & -0.037*** & -0.065*** & -0.170*** & 0.077*** \\
 & (0.001) & (<0.001) & (<0.001) & (<0.001) \\
\quad Students & 0.017 & 0.005 & -0.004 & 0.021 \\
 & (0.279) & (0.876) & (0.907) & (0.596) \\

Education & 0.033*** & 0.040*** & 0.008 & -0.069*** \\
 & (0.002) & (<0.001) & (0.242) & (<0.001) \\

Internet use & 0.045*** & 0.029*** & 0.020** & -0.048*** \\
 & (<0.001) & (<0.001) & (0.023) & (<0.001) \\

Financial conditions & 0.006 & 0.009 & 0.001 & 0.001 \\
 & (0.555) & (0.335) & (0.868) & (0.933) \\

Life satisfaction & 0.128*** & 0.069*** & 0.047*** & -0.054*** \\
 & (<0.001) & (<0.001) & (<0.001) & (<0.001) \\

Age & -0.054*** & -0.057*** & -0.076*** & -0.049*** \\
 & (<0.001) & (<0.001) & (<0.001) & (<0.001) \\

\textit{Gender} &  &  &  &  \\
\quad Woman & -0.026*** & -0.064*** & -0.024*** & 0.016* \\
 & (0.007) & (<0.001) & (0.010) & (0.090) \\
\quad Other / prefer not to say & -0.022 & -0.022 & -0.008 & 0.002 \\
 & (0.815) & (0.831) & (0.938) & (0.987) \\

Foreigner background & 0.000 & 0.029** & -0.017 & -0.010 \\
 & (0.997) & (0.020) & (0.329) & (0.700) \\

Household size & 0.012 & 0.013 & 0.009 & 0.007 \\
 & (0.261) & (0.271) & (0.373) & (0.550) \\

Children $<15$ in household & -0.023** & -0.023** & -0.008 & 0.007 \\
 & (0.045) & (0.043) & (0.570) & (0.658) \\

Community type & 0.025*** & 0.034*** & 0.020** & -0.025*** \\
 & (0.004) & (<0.001) & (0.012) & (0.006) \\

\hline
Observations & 10,935 & 12,583 & 12,583 & 12,583 \\
$R^2$ & 0.2358 & 0.2189 & 0.2754 & 0.1020 \\
Country fixed effects & Yes & Yes & Yes & Yes \\
\end{longtable}
\endgroup

\textbf{Elastic net: feature importance.} The OLS benchmark provides a useful starting point, but standard regression coefficients can be unstable in the presence of correlated predictors and may overfit the in-sample data. The Elastic Net addresses both concerns by imposing a penalization structure that simultaneously performs variable selection and coefficient shrinkage. Table \ref{tab:enet_importance_top4} reports the top predictors ranked by their relative ablation share, i.e. the proportion of the total increase in cross-validated mean squared error (MSE) attributable to each predictor's removal from the model, after partialling out country fixed effects. \\
Trust in the EU is confirmed as the single most important predictor for three of the four outcomes: it accounts for 45.7\% of the total ablation share for General attitudes, 37.8\% for Effects on work, and 27.1\% for Regulation. The only exception is the Use at work index, where technology exposure at work dominates with an ablation share of 76.2\%, while trust in the EU contributes 12.3\%. This pattern is meaningful: while EU trust shapes broad evaluative orientations toward AI (whether one sees AI as beneficial for the economy and society, whether one expects positive effects on working life, and whether one supports regulation of AI at work) attitudes toward specific workplace applications of AI are driven primarily by direct occupational experience with the technology. This distinction is consistent with the theoretical framework developed in section 3: the structural assurance mechanism operates most powerfully in domains where citizens lack first-hand experience and must rely on institutional cues to form their attitudes. Where direct experience is available, as in the case of workplace AI use, it provides a more proximate and informative signal that attenuates the role of institutional trust. \\
The results also reveal the relative positions of other predictors. Trust in national institutions ranks among the top four predictors for three of the four indices (ablation shares of 0.090, 0.129, and 0.078 for General, Effects, and Use respectively), but its contribution is consistently smaller than that of EU trust. This confirms the OLS finding and supports the hypothesis that trust in the EU provides domain-specific structural assurance that is not reducible to generalized national institutional trust. Life satisfaction emerges as a relevant secondary predictor for General attitudes, while education and political interest appear among the top predictors for the Regulation index, suggesting that demand for AI regulation is shaped partly by civic engagement and human capital.

\textbf{Random forest: feature importance.} The Random Forest provides a fully nonparametric complement to the Elastic Net, accommodating arbitrary nonlinearities and interactions among predictors without imposing functional-form assumptions. Table \ref{tab:rf_importance_top4} reports block-wise permutation importance, i.e. the share of total increase in out-of-sample MSE attributable to randomly permuting each predictor block, estimated on the same outcome-specific samples after partialling out country fixed effects. \\
The results are close in line with those of the Elastic Net. Trust in the EU is the most important predictor for General attitudes (importance share 0.381), Effects on work (0.299), and Regulation (0.123), while technology exposure at work is dominant for Use at work (0.689). Trust in national institutions again ranks in the top four for three indices (0.111, 0.113, and 0.082), but with importance consistently below that of EU trust. Life satisfaction appears among the top four for General attitudes and Effects on work. Political interest and occupation emerge among the top four for Regulation, again indicating that the Regulation index has a somewhat distinct predictor profile. \\
The convergence of results across two substantially different modeling approaches, one linear and penalized, the other nonparametric and ensemble-based, strengthens confidence in the robustness of the main finding. The ranking of predictors is not an artifact of linear assumptions, nor is it driven by a particular specification choice. Trust in the EU is reliably the single most important predictor of general AI attitudes, perceived effects on work, and attitudes toward regulation, regardless of whether the analysis allows for nonlinear relationships and complex interactions.

\begin{longtable}{p{5.5cm} *{4}{>{\centering\arraybackslash}p{1.8cm}}}
\caption{Elastic Net predictor importance: Top-4 predictors by relative ablation share (country FE partialled out)}
\label{tab:enet_importance_top4}\\
\hline
 & \textbf{General} & \textbf{Effects} & \textbf{Use} & \textbf{Regulation} \\
\hline
\endfirsthead

\hline
 & \textbf{General} & \textbf{Effects} & \textbf{Use} & \textbf{Regulation} \\
\hline
\endhead

\hline
\endfoot

\hline
\multicolumn{5}{p{15.5cm}}{\footnotesize
\textit{Notes:} The table reports block-level predictive importance from Elastic Net models estimated on outcome-specific samples (stable on covariates and country identifiers, and varying only by outcome missingness) after partialling out country fixed effects. Importance is measured via a cross-validated ablation procedure: starting from the selected Elastic Net model, one predictor (or block) is removed at a time and the resulting increase in cross-validated mean squared error ($\Delta$MSE) is recorded. The reported \textit{importance\_share} expresses each predictor's $\Delta$MSE as a share of the total $\Delta$MSE across predictors (only positive contributions) for the same outcome. Variables labelled ``(block)'' are multi-category covariates represented by multiple dummies (e.g.\ sector, occupation, workplace size, technology exposure, education, internet use). Bold entries denote the top-4 predictors by \textit{importance\_share} within each outcome.
}\\
\endlastfoot

Trust in the EU
& \textbf{0.457} & \textbf{0.378} & \textbf{0.123} & \textbf{0.271} \\

Tech. exp. at work (block)
& \textbf{0.248} & \textbf{0.322} & \textbf{0.762} & 0.028 \\

Life satisfaction
& \textbf{0.131} & \textbf{0.036} & 0.012 & 0.087 \\

Trust in institutions
& \textbf{0.090} & \textbf{0.129} & \textbf{0.078} & 0.000 \\

Age
& 0.018 & 0.020 & \textbf{0.019} & 0.061 \\

Education (block)
& 0.010 & 0.009 & 0.001 & \textbf{0.144} \\

Political interest
& 0.010 & 0.024 & 0.003 & \textbf{0.118} \\

Sector (block)
& 0.003 & 0.001 & 0.001 & \textbf{0.133} \\

\end{longtable}

\begin{longtable}{p{5.5cm} *{4}{>{\centering\arraybackslash}p{1.8cm}}}
\caption{Random Forest predictor importance: Top-4 predictors by block-wise permutation share (country FE partialled out)}
\label{tab:rf_importance_top4}\\
\hline
 & \textbf{General} & \textbf{Effects} & \textbf{Use} & \textbf{Regulation} \\
\hline
\endfirsthead

\hline
 & \textbf{General} & \textbf{Effects} & \textbf{Use} & \textbf{Regulation} \\
\hline
\endhead

\hline
\endfoot

\hline
\multicolumn{5}{p{15.5cm}}{\footnotesize
\textit{Notes:} The table reports block-level predictive importance from Random Forest models estimated on outcome-specific samples after partialling out country fixed effects. Importance is measured using block-wise permutation importance. Entries report the permutation \textit{importance\_share}, i.e.\ each block’s increase in out-of-sample mean squared error as a share of the total positive increase across blocks for that outcome. Bold entries denote the \textbf{top-4 blocks within each outcome}. Because the table pools the top-four blocks separately for each outcome, it may display more than four rows overall (the union of outcome-specific top-four sets)..
}\\
\endlastfoot

Trust in the EU
& \textbf{0.381} & \textbf{0.299} & \textbf{0.123} & \textbf{0.174} \\

Tech. exp. at work (block)
& \textbf{0.187} & \textbf{0.267} & \textbf{0.689} & 0.055 \\

Life satisfaction
& \textbf{0.111} & \textbf{0.047} & \textbf{0.022} & 0.050 \\

Trust in institutions
& \textbf{0.101} & \textbf{0.113} & \textbf{0.082} & 0.033 \\

Sector (block)
& 0.028 & 0.032 & 0.006 & \textbf{0.091} \\

Education
& 0.023 & 0.040 & 0.004 & \textbf{0.104}  \\

Political interest
& 0.023 & 0.025 & 0.009 & \textbf{0.096} \\

\end{longtable}

\textbf{Benchmarking predictive performance.} Table \ref{tab:benchmark_mse_models} compares out-of-sample MSE across four learners: Elastic Net, Random Forest, Gradient Boosting, and Super Learner. The comparison serves to evaluate whether more complex, fully flexible algorithms can substantially improve predictive accuracy beyond what simpler, more interpretable models achieve. \\
The results are clear: the gains from moving to more complex learners are marginal. For General attitudes, MSE ranges from 0.248 (Elastic Net) to 0.235 (Random Forest), with Gradient Boosting and Super Learner falling between these values. The pattern is similar across the other three indices. The best-performing learner does not reduce MSE by more than a few percentage points relative to the Elastic Net. This finding has an important methodological implication: it suggests that the relationship between the available covariates and AI attitudes is well captured by approximately linear specifications, and that the key sources of predictive power are the main effects of a relatively small set of dominant predictors, and in particular trust in the EU and technology exposure, rather than complex interactions or nonlinearities. The limited gains from more flexible learners also imply that the "ceiling" of predictability with these covariates has been approximately reached, and that further improvements would require additional variables not available in the survey (for instance, direct measures of AI literacy, media consumption, or personality traits).

\begin{longtable}{p{2.6cm} >{\centering\arraybackslash}p{1.8cm} >{\centering\arraybackslash}p{2.2cm} >{\centering\arraybackslash}p{2.2cm} >{\centering\arraybackslash}p{2.2cm} >{\centering\arraybackslash}p{2.2cm}}
\caption{Benchmarking out-of-sample predictive performance across learners (country FE partialled out)}
\label{tab:benchmark_mse_models}\\
\hline
 & \textbf{Obs.} & \textbf{Elastic Net} & \textbf{Random Forest} & \textbf{Grad. Boosting} & \textbf{Super Learner} \\
\hline
\endfirsthead

\hline
 & \textbf{Obs.} & \textbf{Elastic Net} & \textbf{Random Forest} & \textbf{Grad. Boosting} & \textbf{Super Learner} \\
\hline
\endhead

\hline
\endfoot

\hline
\multicolumn{6}{p{16.0cm}}{\footnotesize
\textit{Notes:} The table reports out-of-sample mean squared error (MSE) after partialling out country fixed effects from both outcomes and covariates.
Elastic Net and Random Forest entries report the best 10-fold cross-validated MSE at tuned hyperparameters.
Gradient Boosting reports the best 10-fold cross-validated MSE from grid search.
Super Learner reports the outer 10-fold cross-validated MSE from stacking (cross-validated risk minimization across base learners).
All models are estimated on the same outcome-specific samples (stable on $X$ and country identifiers, varying only by outcome missingness).
Lower values indicate better predictive performance.
}\\
\endlastfoot

General      & 10{,}935 & 0.248 & 0.235 & 0.236 & 0.235 \\
Effects      & 12{,}583 & 0.277 & 0.266 & 0.268 & 0.267 \\
Use          & 12{,}583 & 0.315 & 0.306 & 0.310 & 0.309 \\
Regulation   & 12{,}583 & 0.373 & 0.350 & 0.353 & 0.355 \\

\end{longtable}

\textbf{Cluster analysis.} To get a more nuanced understanding of heterogeneity patterns among individuals, we then examine how AI attitudes vary across groups defined by different values of the key predictors highlighted in the previous analysis: trust in EU institutions and technology exposure at work. We choose the former variable as it is the new key predictor introduced in this paper; and we use the latter variable (AI exposure at work) as it is an important factor highlighted in recent literature in the economics and management of AI. The underlying idea of this cluster analysis is that we focus on two well distinct dimensions that predict AI attitudes, and we use them to identify different profiles of AI attitudes (i.e. different groups/types of EU citizens) that have higher and lower values on these two input factors. \\
Table \ref{tab:cluster_indices_eu} reports mean AI attitude indices for four clusters: LL (low exposure, low trust), LH (low exposure, high trust), HL (high exposure, low trust), and HH (high exposure, high trust). The HH cluster, respondents who combine high technology exposure with high EU trust – exhibits the most optimistic attitudes on the three indices General (3.19), Effects (3.13) and Use (2.88); and it shows stronger support for regulation (1.71). By contrast, the LL cluster (low exposure, low trust) exhibits the most pessimistic attitudes across the first three indices (General 2.65, Effects 2.56, Use 2.06), and the weakest support for regulation (1.90). This is consistent with the main hypothesis and it confirms that both predictors contribute positively to AI attitudes. \\
The more informative comparison involves the off-diagonal clusters LH and HL, which allow us to assess the relative contribution of trust versus exposure. For General attitudes and Effects on work, the LH cluster (low exposure but high trust) exhibits attitudes roughly comparable to those of the HL cluster (high exposure but low trust): 2.97 versus 2.91 for General, and 2.87 versus 2.87 for Effects. This suggests that, for these general evaluative dimensions of the effects of AI for the economy, society and working life, trust in EU institutions can compensate for the lack of direct technology experience at work, a pattern directly consistent with the compensatory trust mechanism discussed in section 3. For the Use at work index, by contrast, the HL cluster scores substantially higher than the LH cluster (2.67 versus 2.29), confirming that direct workplace exposure is the dominant factor for attitudes toward specific workplace applications. \\
The Regulation index reveals a particularly interesting pattern. Both high-trust clusters (LH = 1.74, HH = 1.71) express stronger support for regulation than both low-trust clusters (LL = 1.90, HL = 1.84), irrespective of their work exposure level. This confirms the conditional optimism pattern noted above: respondents who trust the EU and hold more favorable general attitudes toward AI are simultaneously more supportive of its regulation. Notably, the HH cluster, the most optimistic about AI on all other dimensions, also expresses the strongest support for regulation. This pattern is consistent with a profile of civically engaged and informed citizens who are simultaneously aware of both the benefits and the risks of AI. The predictors most strongly associated with this profile in the regression models – EU trust, education, political interest – mirror what the broader literature has characterized as reflective engagement with technology: awareness and knowledge tend to produce more nuanced rather than more polarized attitudes \citep{gillespie2023trust}. These citizens appear to view regulation not as an impediment to technological progress but as a necessary condition for its responsible deployment.

\begin{table}[H]
\centering
\caption{AI-related indices by clusters of AI exposure and trust in EU institutions}
\label{tab:cluster_indices_eu}
\begin{tabular}{lcccc}
\hline
Index & LL & LH & HL & HH \\
\hline
General & 2.65 & 2.97 & 2.91 & 3.19 \\
Effects & 2.56 & 2.87 & 2.87 & 3.13 \\
Use & 2.06 & 2.29 & 2.67 & 2.88 \\
Regulation & 1.90 & 1.74 & 1.84 & 1.71 \\
\hline
$N$ & 4,094 & 4,010 & 1,639 & 2,121 \\
\hline
\end{tabular}
\begin{flushleft}
\footnotesize
\emph{Notes:} Clusters are defined jointly by exposure to AI at work and trust in EU institutions. The first letter refers to exposure (L = low, H = high), while the second refers to trust in EU institutions (L = low, H = high). Thus, LL = low exposure--low trust, LH = low exposure--high trust, HL = high exposure--low trust, and HH = high exposure--high trust. These labels are assigned on the basis of the cluster centroids: in the two-category exposure indicator used for the cluster analysis, mean exposure is 1.00 in low-exposure clusters and 2.00 in high-exposure clusters, while mean trust in EU institutions is about 2.65--2.76 in low-trust clusters and 4.17--4.21 in high-trust clusters. The marginal \textit{Never worked} category of the exposure variable is excluded from the cluster analysis because it does not identify either high or low workplace exposure; this removes 917 respondents from the common work-related sample. Lower values of the \textit{Regulation} index indicate a stronger demand for regulation. The reported sample sizes refer to the common sample used for the three work-related indices, \textit{Effects}, \textit{Use}, and \textit{Regulation}, after excluding the \textit{Never worked} category and observations with missing values in the clustering variables. The \textit{General} index is constructed on its nested complete sample and may therefore be based on a slightly smaller number of observations.
\end{flushleft}
\end{table}

\textbf{Summary and discussion.} Taken together, the results provide substantial support for the paper’s novel hypothesis. Trust in the European Union is positively associated with favorable attitudes toward artificial intelligence among European citizens, net of trust in national institutions and a comprehensive set of individual-level characteristics and controls. This finding is robust across a linear penalized model (Elastic Net) and a nonparametric ensemble method (Random Forest), and it holds for three of the four AI attitude dimensions examined. The only exception is the Use at work index, where direct occupational exposure to technology is the dominant predictor. This confirms that the institutional trust mechanism operates most strongly where citizens lack first-hand experience and must rely on institutional cues. \\
The consistent finding that EU trust outperforms national trust as a predictor is in line with the domain-specific structural assurance mechanism discussed in section 3. The EU’s regulatory architecture for digital technologies, such as the GDPR, the AI Act, and the broader digital regulation framework, constitutes a visible, codified, and domain-specific form of institutional assurance that appears to be more directly relevant to citizens’ AI-related evaluations than their generalized confidence in national government. This finding extends the existing literature on institutional trust and technology attitudes, which has focused almost exclusively on national-level trust \citep{carter2005utilization, warkentin2002encouraging, romanov2025state}, by demonstrating that supranational institutional trust carries independent predictive content in the European context. \\
Perhaps the most distinctive finding of the analysis concerns the Regulation index, and the pattern we have termed conditional optimism. Across all models and the cluster analysis, individuals who trust the EU and who are more favorable toward AI on general, work-related, and use-related dimensions are simultaneously more supportive of AI regulation in the workplace. This finding is difficult to reconcile with a simple pro-technology enthusiasm story, in which favorable attitudes would be expected to coincide with resistance to regulatory constraints. It is, however, fully consistent with the structural assurance mechanism derived from \cite{mcknight1998initial}: if citizens’ optimism about AI is grounded in their confidence that institutional safeguards are in place, then support for regulation is not a contradiction of that optimism, but a logical consequence of it. These citizens are optimistic because they expect AI to be regulated, and they support regulation precisely because they regard it as the institutional foundation that makes AI trustworthy. \\
This interpretation resonates with the EU’s own regulatory philosophy, which has explicitly framed AI governance as enabling rather than restricting innovation. The AI Act is presented as a framework for promoting trustworthy AI, not one that impedes technological progress. Citizens who trust the EU may have internalized this framing, viewing regulation and technological openness as complementary rather than antagonistic. The finding is also consistent with \cite{scantamburlo2025aiaeurope}, who found that regulation by national authorities was rated as the most important trust-building mechanism across eight European countries, and with \cite{oshaughnessy2023governs}, who showed that citizens distinguish between the perceived value of AI applications and their confidence in AI governance. From a Luhmann's perspective, the pattern reflects the logic of system trust: citizens who place trust in complex institutional systems do so on the basis that those systems are governed by reliable mechanisms of oversight and accountability. Support for regulation is thus an expression of system trust. \\
The alternative interpretation – that EU trust proxies for a cosmopolitan, pro-science value orientation rather than operating through domain-specific structural assurance – cannot be definitively ruled out since we lack indicators in our dataset that may measure and control for this dimension. However, several features of the results reduce its plausibility. First, the analysis controls for a wide range of value-related covariates, including education, political interest, life satisfaction, and internet use. Second, the conditional optimism pattern, whereby EU trust predicts both positive AI attitudes and stronger support for regulation, is more naturally explained by a structural assurance mechanism than by a general modernization orientation, which would not necessarily predict pro-regulatory attitudes. Third, the cluster analysis shows that high EU trust can compensate for low technology exposure in shaping broad AI attitudes, which is consistent with the compensatory trust mechanism rather than with a simple value-orientation story.

\section{Conclusions and policy implications}
This paper has investigated the determinants of public attitudes toward artificial intelligence among European citizens, with a focus on the role of trust in EU institutions. Drawing on Luhmann's theory of system trust, Giddens's account of trust in expert systems, and McKnight et al.’s concept of institution-based trust, we argued that the EU’s position as the primary supranational regulator of digital technologies provides a form of structural assurance that shapes citizens' attitudes toward AI. Using Eurobarometer data covering nearly 13,000 respondents across 27 EU countries, and employing machine learning statistical models (Elastic Net, Random Forest), we found that trust in the EU is the single most important predictor of individuals’ AI attitudes, outperforming trust in national institutions, technology exposure, and a comprehensive set of individual-level controls. The only exception is attitudes toward specific workplace uses of AI, where direct occupational exposure turns out to be the strongest predictor. We also documented a pattern of conditional optimism: citizens who trust the EU and hold more favorable views of AI simultaneously express stronger support for its regulation. \\
These findings have some important policy implications. The first concerns the democratic legitimacy of EU AI governance. The conditional optimism result suggests that European citizens, on average, do not experience the EU’s regulatory approach in the digital domain – the AI Act, the GDPR, and the broader digital governance framework – as a constraint on technological progress. Rather, their openness to AI appears to go hand in hand with their support for its regulation. This finding provides empirical grounding for the EU’s regulatory philosophy, which has framed AI governance as enabling trustworthy innovation rather than restricting it. According to our results, citizens who trust the EU appear to have internalized this framing: they are optimistic about AI precisely because they expect it to be governed responsibly, and they support regulation as a condition of that optimism. \\
A second implication concerns the role of regulation in the AI diffusion process. The conventional framing in the competitiveness debate treats regulation as a cost imposed after innovation has occurred, i.e. a necessary but costly response to technological change. Our results suggest a different dynamic: institutional trust, grounded in credible regulatory frameworks, appears to be a precondition for public acceptance of AI, not merely a consequence of its diffusion. If citizens’ willingness to embrace AI depends on their confidence that it will be adequately governed, then regulation is not just a downstream response to technological adoption but an upstream input into it. This reframes the relationship between regulation and innovation: rather than viewing them as a trade-off, the evidence is consistent with a complementary relationship in which regulatory credibility facilitates the public acceptance that technology diffusion requires. \\
A third implication concerns the level at which regulatory credibility is established. Our finding that EU trust outperforms national trust as a predictor of AI attitudes suggests that the supranational level is where citizens are anchoring their confidence in digital technology governance. The EU’s centralized regulatory architecture appears to provide a form of structural assurance that fragmented national approaches do not. This speaks to the ongoing debate about subsidiarity in digital governance, and provides indirect evidence that EU-level coordination in AI regulation is not only institutionally efficient but also aligned with where citizens’ trust is actually located. \\
These implications should be qualified by pointing out again an important caveat. The cross-sectional nature of the data limits the strength of causal claims. While our analysis controls for a wide range of individual-level covariates and the results are robust across different modeling approaches, the possibility that EU trust and AI attitudes are jointly driven by underlying value orientations (such as cosmopolitanism or pro-science dispositions) cannot be definitively ruled out. In fact, our analysis has made use of machine learning methods that focus on prediction, rather than causal inference; and the paper has been careful to avoid any explicit causal interpretation of the results. However, to extend this research, future studies using longitudinal data or experimental designs would be needed to investigate these causal mechanisms further.

\bibliographystyle{apalike}
\bibliography{bibl_v2}

\end{document}


\maketitle
\thispagestyle{empty}

\tableofcontents

\newpage

\section{Additional Tables and Figures}

\begin{figure}[H]
    \centering
    \includegraphics[width=\textwidth]{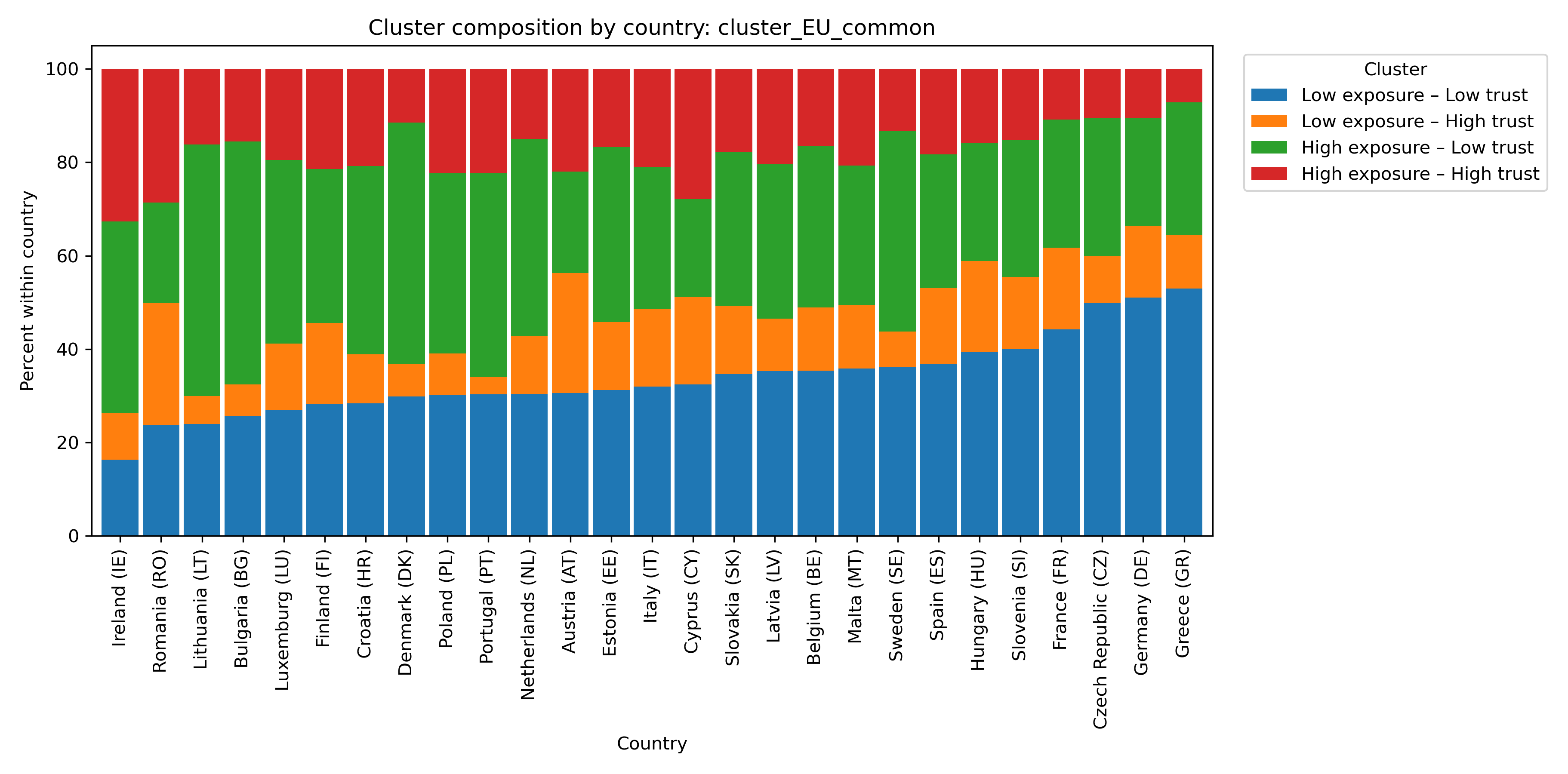}
    \caption{Composition of EU-wide AI attitude clusters by country.}
    \label{fig:cluster_eu_by_country}
    \begin{minipage}{0.95\textwidth}
        \footnotesize
        \textit{Notes:} The figure reports the percentage distribution of individuals across the four EU-wide attitude clusters within each country. Cluster membership is based on exposure to AI at work and trust in EU institutions. Percentages are computed within countries, so that each bar sums to 100. Countries are ordered by the share of individuals in Cluster~1 (low--low profile), from lowest to highest.
    \end{minipage}
\end{figure}

This section reports supplementary tables and figures that complement the descriptive and empirical analysis presented in the main text. These materials provide additional documentation on the construction and interpretation of the variables used in the paper. Specifically, Table~\ref{tab:appendix_outcome_items} reports the full wording of the survey items used to construct the four AI attitude indices; Table~\ref{tab:appendix_predictor_definitions} provides detailed definitions of the predictor and control variables; Table~\ref{tab:country_means_abs} reports country-level means of the four outcome indices; and Figure~\ref{fig:cluster_eu_by_country} describes the country composition of the EU-wide attitude clusters discussed in the main analysis.

\begin{longtable}{P{1.2cm} J{13.2cm}}
\caption{Full definition of the survey items used to construct the four AI attitude indices}
\label{tab:appendix_outcome_items} \\
\toprule
\textbf{Code} & \textbf{Question} \\
\midrule
\endfirsthead

\multicolumn{2}{l}{\tablename\ \thetable\ -- \textit{continued from previous page}} \\
\toprule
\textbf{Code} & \textbf{Question} \\
\midrule
\endhead

\midrule
\multicolumn{2}{r}{\textit{continued on next page}} \\
\endfoot

\bottomrule
\multicolumn{2}{J{14.4cm}}{\footnotesize \textit{Notes}: The table reports the survey items used to construct the outcome indices analysed in the paper. Items are grouped according to the corresponding index. All items are originally measured on four-point Likert-type scales, with item-specific response labels. Coding and harmonisation procedures, including reverse-coding where applicable, are described in the main text.} \\
\endlastfoot

\multicolumn{2}{l}{\textbf{General attitudes}} \\
\addlinespace[0.15cm]
Q01 & In your view, what impact do the most recent digital technologies, including Artificial Intelligence, currently have on the economy? \\
Q02 & In your view, what impact do the most recent digital technologies, including Artificial Intelligence, currently have on society? \\
Q03 & In your view, what impact do the most recent digital technologies, including Artificial Intelligence, currently have on your quality of life? \\
Q04 & In your view, what impact do the most recent digital technologies, including Artificial Intelligence, currently have on social security benefits? \\
Q05 & To what extent do you agree or disagree with the following statement: Robots and Artificial Intelligence are a good thing for society, because they help people do their jobs or carry out daily tasks at home. \\

\addlinespace[0.25cm]
\multicolumn{2}{l}{\textbf{Effects on work}} \\
\addlinespace[0.15cm]
Q06 & How positively or negatively do you perceive the use of robots and Artificial Intelligence in the workplace? \\
Q07 & To what extent do you agree or disagree with the following statement: Artificial Intelligence is necessary as it can do jobs that are seen as boring or repetitive. \\
Q08 & To what extent do you agree or disagree with the following statement: Robots and Artificial Intelligence increase the pace at which workers complete tasks. \\
Q09 & To what extent do you agree or disagree with the following statement: Robots and Artificial Intelligence can be used to make accurate decisions in the workplace. \\
Q10 & To what extent do you agree or disagree with the following statement: Robots and Artificial Intelligence should be used more widely outside the workplace. \\

\addlinespace[0.25cm]
\multicolumn{2}{l}{\textbf{Use at work}} \\
\addlinespace[0.15cm]
Q11 & In general, how positively or negatively do you perceive the use of digital technologies, including Artificial Intelligence, in the workplace for gathering additional information on applicants for a job? \\
Q12 & In general, how positively or negatively do you perceive the use of digital technologies, including Artificial Intelligence, in the workplace for selecting applicants for a job? \\
Q13 & In general, how positively or negatively do you perceive the use of digital technologies, including Artificial Intelligence, in the workplace for allocating tasks to workers or managing their working schedules and shifts? \\
Q14 & In general, how positively or negatively do you perceive the use of digital technologies, including Artificial Intelligence, in the workplace for collecting, processing, and storing workers' personal data? \\
Q15 & In general, how positively or negatively do you perceive the use of digital technologies, including Artificial Intelligence, in the workplace for improving workers' safety and security? \\
Q16 & In general, how positively or negatively do you perceive the use of digital technologies, including Artificial Intelligence, in the workplace for monitoring workers? \\
Q17 & In general, how positively or negatively do you perceive the use of digital technologies, including Artificial Intelligence, in the workplace for assessing workers' performance? \\
Q18 & In general, how positively or negatively do you perceive the use of digital technologies, including Artificial Intelligence, in the workplace for automatically firing workers? \\

\addlinespace[0.25cm]
\multicolumn{2}{l}{\textbf{Regulation for work}} \\
\addlinespace[0.15cm]
Q19 & How important, if at all, do you think the following rule would be in addressing risks and maximizing the benefits of digital technologies, including Artificial Intelligence, in the workplace: protecting workers' privacy? \\
Q20 & How important, if at all, do you think the following rule would be in addressing risks and maximizing the benefits of digital technologies, including Artificial Intelligence, in the workplace: prohibiting fully automated decision-making processes? \\
Q21 & How important, if at all, do you think the following rule would be in addressing risks and maximizing the benefits of digital technologies, including Artificial Intelligence, in the workplace: limiting the automated monitoring of employees? \\
Q22 & How important, if at all, do you think the following rule would be in addressing risks and maximizing the benefits of digital technologies, including Artificial Intelligence, in the workplace: enforcing more transparency in the use of digital technologies to handle HR decision-making? \\
Q23 & How important, if at all, do you think the following rule would be in addressing risks and maximizing the benefits of digital technologies, including Artificial Intelligence, in the workplace: involving workers and their representatives in the design and adoption of new technologies? \\

\end{longtable}

\begin{longtable}{P{3.7cm} J{11.1cm}}
\caption{Definition of predictor variables}
\label{tab:appendix_predictor_definitions} \\
\toprule
\textbf{Predictor} & \textbf{Definition and operationalization} \\
\midrule
\endfirsthead

\multicolumn{2}{l}{\tablename\ \thetable\ -- \textit{continued from previous page}} \\
\toprule
\textbf{Predictor} & \textbf{Definition and operationalization} \\
\midrule
\endhead

\midrule
\multicolumn{2}{r}{\textit{continued on next page}} \\
\endfoot

\bottomrule
\multicolumn{2}{J{14.8cm}}{\footnotesize \textit{Notes}: The table reports the predictor variables used in the empirical analysis. Ordinal variables are retained in their ordered form, while nominal categorical variables are included as sets of dummy variables.} \\
\endlastfoot

\multicolumn{2}{l}{\textbf{Trust and politics}} \\
\addlinespace[0.15cm]

Trust in EU institutions 
& The variable is based on the respondent's general image of the European Union and is recoded on an ordered scale from very negative to very positive. Higher values indicate a more positive evaluation of the EU. It is used as a proxy for supranational institutional trust. \\

Trust in national institutions 
& The variable captures the respondent's perception of whether laws and rules are applied fairly in their country. Higher values indicate stronger trust in the fairness and impartiality of domestic institutions. It is used as a proxy for domestic institutional trust and perceived rule-of-law quality. \\

Political interest 
& Ordered index of political engagement based on the frequency with which respondents discuss political matters at the national, European, and local level. The variable distinguishes respondents with no, low, medium, and strong political interest. \\

\addlinespace[0.25cm]
\multicolumn{2}{l}{\textbf{Work and AI exposure}} \\
\addlinespace[0.15cm]

Exposure to AI at work 
& The variable distinguishes respondents with high exposure and low exposure to digital technologies and Artificial Intelligence in the workplace. Exposure is based on whether these technologies have been used in the respondent's current or previous workplace for management-related activities, including hiring workers, allocating tasks, managing work schedules, monitoring workers' activities, assessing workers' performance, and enforcing safety measures. High exposure identifies respondents reporting more frequent use of these technologies across these activities, while low exposure identifies respondents reporting rare or no use. The never-worked category is included to retain respondents without current or previous workplace experience in the sample. \\

Occupation 
& Categorical variable describing the respondent's labour-market position. Categories distinguish self-employed workers, managers, other white-collar workers, manual workers, house persons, unemployed respondents, and students. This variable captures broad differences in occupational status and task profiles. \\

Employment status 
& Three-category variable distinguishing self-employed respondents, employed respondents, and respondents not currently working. It is used to capture broad differences in labour-market attachment, job security, and exposure to workplace technologies. \\

Sector of activity 
& Extended sector classification combining the respondent's reported sector of work with additional categories for respondents outside employment. Categories include agriculture, forestry and fishing; manufacturing; logistics; services including retail trade, accommodation, transportation and food services; public sector; other sectors; house persons; unemployed respondents; and students. \\

Workplace size 
& Size of the respondent's workplace. Categories are: 1 worker, 2--9 workers, 10--49 workers, 50--250 workers, more than 250 workers, and no workers. The final category is used to retain respondents without a current workplace in the sample. \\

\addlinespace[0.25cm]
\multicolumn{2}{l}{\textbf{Individual traits}} \\
\addlinespace[0.15cm]

Education 
& Ordered four-category measure of educational attainment. The categories range from low education to postgraduate education. The variable is used as a proxy for human capital and general cognitive/digital readiness. \\

Internet use 
& Ordered three-category measure of general digital engagement. The variable distinguishes respondents with no or rare Internet use, intermediate Internet use, and intensive Internet use. It is used as a compact proxy for basic digital access and intensity of online engagement. \\

Financial condition 
& Ordered measure of economic vulnerability based on the self-reported frequency of difficulties in paying bills during the previous twelve months. Categories distinguish respondents who report difficulties most of the time, from time to time, or almost never/never. Higher values correspond to better financial conditions and lower economic vulnerability. \\

Life satisfaction 
& Ordered measure of overall subjective well-being. The variable ranges from not at all satisfied to very satisfied with life. It is included to account for baseline differences in subjective well-being. \\

Age 
& Respondent's exact age in years. The analysis restricts the main sample to working-age respondents. Age is included as a continuous predictor capturing life-cycle differences in exposure to, familiarity with, and attitudes towards digital technologies. \\

Gender 
& Categorical variable reporting the respondent's gender. Categories distinguish men, women, and respondents selecting none of the above / non-binary / do not recognize themselves in the listed categories / prefer not to say. \\

Foreign background 
& Binary indicator equal to one when the respondent reports a nationality different from the country where the interview was conducted, and zero otherwise. The variable is used as a proxy for foreign or migration background. \\

Household size 
& Ordered measure of the number of household members, grouped into four categories: one person, two persons, three persons, and four or more persons. It controls for household composition and family constraints. \\

Children in household 
& Binary indicator equal to one if at least one child younger than 15 lives in the respondent's household, and zero otherwise. It captures care responsibilities and household composition. \\

\addlinespace[0.25cm]
\multicolumn{2}{l}{\textbf{Context}} \\
\addlinespace[0.15cm]

Community type 
& Ordered measure of the type of community in which the respondent lives. Categories distinguish rural areas or villages, small or medium-sized towns, and large towns. The variable is used as a proxy for territorial context, local labour-market structure, urbanisation, and digital opportunity structures. \\

Country fixed effects 
& Set of country dummy variables identifying the country in which the interview was conducted. Country fixed effects absorb time-invariant cross-country differences in institutions, labour markets, culture, survey implementation, and general national context. \\

\end{longtable}

\begin{table}[htbp]
\centering
\scriptsize
\caption{Country-level means of AI attitude indices}
\label{tab:country_means_abs}
\begin{threeparttable}
\begin{tabular}{lcccc}
\toprule
Country & General & Effects & Use & Regulation \\
\midrule
Austria (AT) & 2.986 & 2.903 & 2.505 & 1.651 \\
Belgium (BE) & 2.794 & 2.750 & 2.396 & 1.891 \\
Bulgaria (BG) & 2.999 & 2.921 & 2.554 & 1.914 \\
Cyprus (CY) & 2.909 & 2.806 & 2.471 & 1.781 \\
Czech Republic (CZ) & 2.856 & 2.868 & 2.309 & 1.896 \\
Germany (DE) & 2.775 & 2.726 & 2.203 & 1.815 \\
Denmark (DK) & 3.004 & 2.986 & 2.268 & 1.702 \\
Estonia (EE) & 3.123 & 3.029 & 2.404 & 1.771 \\
Spain (ES) & 2.998 & 2.754 & 2.425 & 1.790 \\
Finland (FI) & 2.973 & 2.864 & 2.331 & 1.500 \\
France (FR) & 2.660 & 2.654 & 2.104 & 1.659 \\
Greece (GR) & 2.886 & 2.719 & 2.223 & 1.716 \\
Croatia (HR) & 2.964 & 2.748 & 2.407 & 2.020 \\
Hungary (HU) & 2.828 & 2.672 & 2.380 & 1.805 \\
Ireland (IE) & 3.079 & 2.973 & 2.484 & 1.617 \\
Italy (IT) & 2.826 & 2.776 & 2.425 & 1.900 \\
Lithuania (LT) & 3.166 & 2.978 & 2.309 & 1.772 \\
Luxembourg (LU) & 2.903 & 2.685 & 2.217 & 1.658 \\
Latvia (LV) & 3.001 & 2.942 & 2.488 & 1.768 \\
Malta (MT) & 3.078 & 2.964 & 2.642 & 1.743 \\
Netherlands (NL) & 2.800 & 2.779 & 2.308 & 1.622 \\
Poland (PL) & 2.927 & 2.880 & 2.531 & 2.116 \\
Portugal (PT) & 2.861 & 2.736 & 2.415 & 1.921 \\
Romania (RO) & 2.726 & 2.629 & 2.463 & 2.074 \\
Sweden (SE) & 2.954 & 2.791 & 2.308 & 1.652 \\
Slovenia (SI) & 2.811 & 2.846 & 2.317 & 1.747 \\
Slovakia (SK) & 3.000 & 2.992 & 2.457 & 1.853 \\
\bottomrule
\end{tabular}
\begin{tablenotes}[flushleft]
\scriptsize
\item \textit{Notes:} The table reports country-level arithmetic means of the four AI attitude indices on their original 1--4 scale. Higher values indicate more positive attitudes in the \textit{General}, \textit{Effects}, and \textit{Use} dimensions. For the \textit{Regulation} dimension, higher values indicate weaker demand for regulatory constraints, since the underlying items range from very important to not at all important.
\end{tablenotes}
\end{threeparttable}
\end{table}

\section{Construction of composite indicators}
\label{app:composite_indicators}

This section documents the construction of the composite outcome indicators used in the analysis. The indicators are built from the survey items measuring the four dimensions of attitudes towards AI and digital technologies that we analyse: \textit{General} attitudes, perceived \textit{Effects} on work, perceived \textit{Use} at work, and demand for \textit{Regulation} in the workplace. The selection and grouping of items are first guided by the conceptual structure of the questionnaire and by the literature on attitudes towards AI, digital technologies, and work. We then complement this conceptual classification with a set of empirical diagnostics. Specifically, we inspect the pairwise item-level correlation structure, describe the sample construction and common-missingness rules, report PCA diagnostics by item block, and finally show the correlation structure of the selected items after applying the final missing-value rules.

\subsection{Correlation structure of candidate items}
\label{app:candidate_item_correlations}

\begin{figure}[H]
    \centering
    \includegraphics[width=\textwidth]{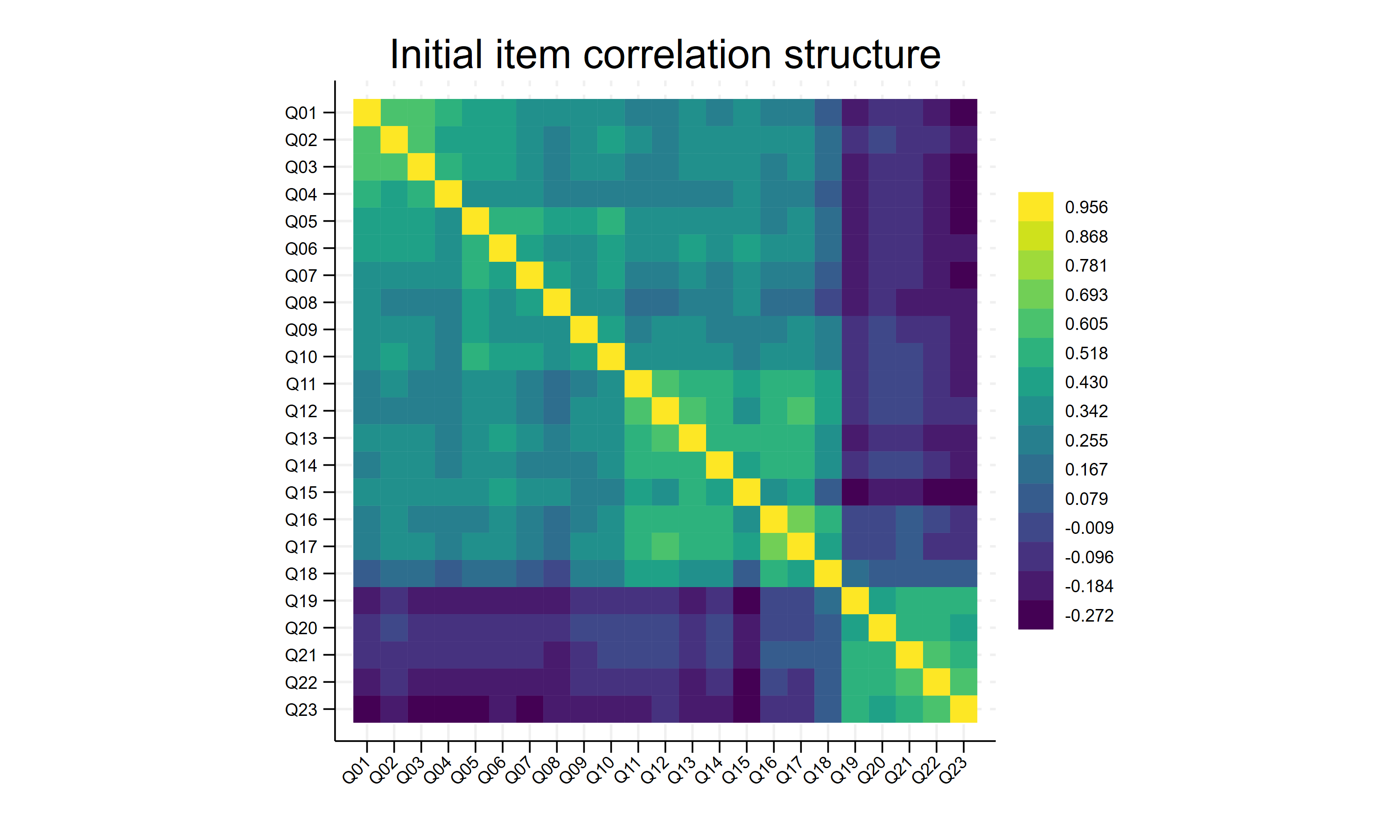}
    \caption{Initial item-level correlation structure}
    \label{fig:appendix_heatmap_initial_pairwise}
    \vspace{0.10cm}
    \begin{minipage}{0.95\textwidth}
    \footnotesize
    \textit{Notes}: The figure reports pairwise Pearson correlations among the candidate items used to construct the composite indicators. The sample is restricted to respondents aged 18--65 and excludes pensioners. Correlations are computed pairwise, so each cell uses all available observations for the corresponding pair of items. Items Q01--Q05 refer to general attitudes, Q06--Q10 to perceived effects on work, Q11--Q18 to perceived use of AI and digital technologies at work, and Q19--Q23 to regulation for work. All items are coded so that higher values indicate more positive attitudes, except the regulation items, where higher values indicate weaker demand for regulation.
    \end{minipage}
\end{figure}

As a first step, we inspect the item-level correlation structure. Figure~\ref{fig:appendix_heatmap_initial_pairwise} reports pairwise Pearson correlations among the candidate items, after restricting the sample to working-age respondents and excluding retired workers, in order to focus on the current and potential future labour force. The heatmap shows a clear block structure: items belonging to the same conceptual dimension tend to be more strongly correlated with one another than with items in other dimensions. The regulation items also form a distinct cluster, while their correlations with the other attitudinal items are often negative because higher values on the regulation scale capture a more permissive attitude towards AI and digital technologies, namely weaker demand for regulatory constraints. This direction is consistent with the other indices, where higher values indicate more favourable attitudes towards AI.

\subsection{Common missingness and sample construction}
\label{app:missingness_sample_construction}

We next examine common missingness across the items used to construct the composite indicators. To maintain a stable and comparable estimation sample while avoiding an excessive reduction in sample size, we define the main common-missingness rule using the three work-related indices: \textit{Effects}, \textit{Use}, and \textit{Regulation}. This choice is consistent with the focus of the paper on attitudes towards AI and digital technologies in the labour-market domain. As shown in Table~\ref{tab:appendix_missingness_sample}, 12,843 respondents have complete information on all items entering these three indices, corresponding to 76.29\% of the reference sample. The \textit{General} index is then treated as a nested outcome within this work-related sample. Imposing complete information also on the \textit{General} items would reduce the sample from 12,843 to 11,114 observations, implying a loss of 1,729 respondents, or 13.46\% of the work-related complete sample. We therefore keep the three work-related indices on their common sample and construct the \textit{General} index only for respondents with complete information on its own items.

\begin{table}[H]
\centering
\footnotesize
\caption{Common missingness and analysis samples}
\label{tab:appendix_missingness_sample}
\begin{threeparttable}
\begin{tabular}{lccc}
\toprule
Sample definition & Observations & \% of previous sample & \% of full sample \\
\midrule
Full survey sample & 26,404 & -- & 100.00 \\
Working-age respondents, excluding pensioners & 16,835 & 63.76 & 63.76 \\
Complete items for \textit{Effects}, \textit{Use}, and \textit{Regulation} & 12,843 & 76.29 & 48.64 \\
Complete items also for \textit{General} & 11,114 & 86.54 & 42.09 \\
\bottomrule
\end{tabular}
\begin{tablenotes}[flushleft]
\footnotesize
\item \textit{Notes}: The table reports the sample construction used for the composite indicators. The working-age sample restricts respondents to ages 18--65 and excludes pensioners. The three work-related indices are \textit{Effects}, \textit{Use}, and \textit{Regulation}. The \textit{General} index is constructed as a nested outcome within the complete work-related sample. The reduction from 12,843 to 11,114 observations corresponds to 1,729 respondents, equal to 13.46\% of the complete work-related sample.
\end{tablenotes}
\end{threeparttable}
\end{table}

\subsection{Principal component analysis}
\label{app:pca_composite_indicators}

As an additional step, we perform a principal component analysis separately for each group of items used to construct the composite indicators. The PCA is not used to define the final indices, which remain simple averages of the selected items, but to assess whether the items within each block load coherently on a common first component. We prefer simple averages because they preserve the original 1--4 scale, are directly interpretable, and make the outcomes comparable across indices and empirical model specifications. Table~\ref{tab:appendix_pca_summary} shows that, for all four indices, the first component has an eigenvalue clearly above one and explains between 51.85\% and 60.58\% of the total variance. Moreover, all selected items load positively on the first component within their respective block. This supports the interpretation of each index as a coherent composite indicator.

\begin{table}[H]
\centering
\footnotesize
\caption{Principal component analysis by composite indicator}
\label{tab:appendix_pca_summary}
\begin{threeparttable}
\begin{tabular}{lcccc}
\toprule
Index & Observations & Items & First eigenvalue & Variance explained by PC1 \\
\midrule
\textit{General} & 11,114 & 5 & 2.985 & 59.71\% \\
\textit{Effects} & 12,843 & 5 & 2.592 & 51.85\% \\
\textit{Use} & 12,843 & 8 & 4.360 & 54.50\% \\
\textit{Regulation} & 12,843 & 5 & 3.029 & 60.58\% \\
\bottomrule
\end{tabular}
\begin{tablenotes}[flushleft]
\footnotesize
\item \textit{Notes}: The table reports the first eigenvalue and the share of variance explained by the first principal component for each item block. PCA is performed on the correlation matrix. For \textit{General}, the analysis uses the nested sample with complete information on the general-attitude items within the work-related complete sample. For \textit{Effects}, \textit{Use}, and \textit{Regulation}, the analysis uses the common complete sample for the three work-related indices. The loadings on the first component are positive for all selected items: 0.390--0.476 for \textit{General}, 0.421--0.466 for \textit{Effects}, 0.282--0.387 for \textit{Use}, and 0.416--0.468 for \textit{Regulation}. For \textit{Regulation}, items enter in the direction used in the index, where higher values indicate weaker demand for regulatory constraints.
\end{tablenotes}
\end{threeparttable}
\end{table}

\subsection{Correlation structure of selected items}
\label{app:final_item_correlations}

\begin{figure}[H]
    \centering
    \includegraphics[width=\textwidth]{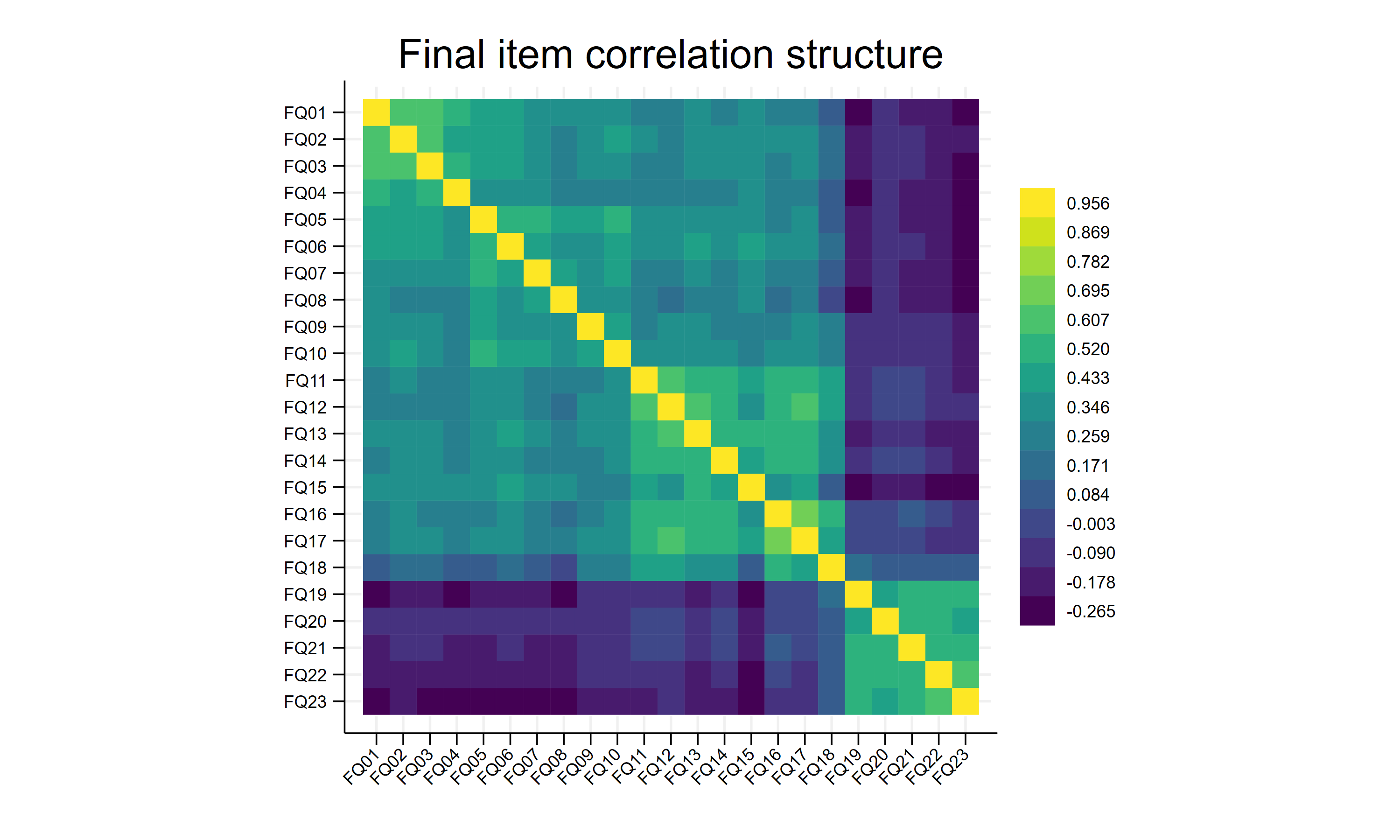}
    \caption{Final item-level correlation structure}
    \label{fig:appendix_heatmap_final_pairwise}
    \vspace{0.10cm}
    \begin{minipage}{0.95\textwidth}
    \footnotesize
    \textit{Notes}: The figure reports pairwise Pearson correlations among the selected items after applying the missing-value rules used for composite-index construction. Items FQ01--FQ05 refer to \textit{General} attitudes, FQ06--FQ10 to \textit{Effects} on work, FQ11--FQ18 to \textit{Use} at work, and FQ19--FQ23 to \textit{Regulation} for work. Work-related items are observed on the common complete sample for \textit{Effects}, \textit{Use}, and \textit{Regulation}. General-attitude items are observed on the nested sample with complete information on the \textit{General} block. Correlations are computed pairwise, so each cell uses all available observations for the corresponding pair of selected items. All items are coded so that higher values indicate more favourable attitudes towards AI and digital technologies, except the regulation items, where higher values indicate weaker demand for regulatory constraints.
    \end{minipage}
\end{figure}

Finally, we re-estimate the item-level correlation structure after applying the missing-value rules used for index construction. Figure~\ref{fig:appendix_heatmap_final_pairwise} confirms that the selected items preserve a clear block structure in the final analysis samples. The \textit{General}, \textit{Effects}, \textit{Use}, and \textit{Regulation} items remain internally correlated and empirically distinguishable from one another. The item Q05 is positively related to both the general-attitude and work-related blocks, reflecting its broader wording on robots and AI as a good thing for society and as technologies that help people do their jobs or carry out daily tasks at home. We therefore retain it in the \textit{General} index, where it is conceptually closer to a broad evaluation of AI in society and everyday life than to a specific labour-market outcome.

